\documentclass[a4paper,11pt]{article}

\usepackage{jheppub} 
\usepackage{lineno}
\usepackage{tikz}
\usepackage{graphicx}
\usepackage[normalem]{ulem}
\usetikzlibrary{arrows.meta,decorations.markings}
\usepackage{enumitem}

\usepackage{comment} 
\preprint{RIKEN-iTHEMS-Report-26}

\title{
Schwinger–Keldysh Worldline EFT with Macroscopic State Variables
}

\newcommand{\dd}{\mathrm{d}}
\DeclareMathOperator{\Tr}{Tr}
\newcommand{\abs}[1]{\lvert#1\rvert}

\author[a]{Masataka Ishikawa,}
\author[b, c]{Kanji Nishii,}
\author[a,d]{Toshifumi Noumi}
\author[a]{and Kaho Yoshimura}

\affiliation[a]{Graduate School of Arts and Sciences, The University of Tokyo,
Komaba, Meguro-ku, Tokyo 153-8902, Japan}
\affiliation[b]{Graduate School of Science and Technology, Keio University,
Yokohama, Kanagawa 223-8522, Japan}
\affiliation[c]{Quantum Computing Center, Keio University,
3-14-1 Hiyoshi, Kohoku-ku, Yokohama, Kanagawa 223-8522, Japan}
\affiliation[d]{RIKEN Center for Interdisciplinary Theoretical and Mathematical Sciences (iTHEMS), RIKEN, Wako 351-0198, Japan}

\emailAdd{marlborough@g.ecc.u-tokyo.ac.jp}
\emailAdd{kanji.nishii@keio.jp}
\emailAdd{tnoumi@g.ecc.u-tokyo.ac.jp}
\emailAdd{yoshimura-kaho848@g.ecc.u-tokyo.ac.jp}

\abstract{
We develop a Schwinger–Keldysh worldline effective field theory (EFT) that describes the motion of a compact object together with the evolution of its macroscopic internal state. In a minimal realization, we promote the induced einbein to a physical state variable by restricting worldline reparameterizations to rigid translations of an internal clock. For an object in local thermal equilibrium, this variable is proportional to the inverse temperature. EFT parameters such as the intrinsic mass and tidal couplings can evolve through their dependence on the einbein. We also show how to incorporate additional state variables, such as the chemical potential of a charged object. We apply this framework to the linear tidal response and Gaussian quadrupole fluctuations of a neutral, spinless, isotropic compact object.
In local thermal equilibrium, dynamical KMS symmetry relates these fluctuations to the dissipative part of the tidal response and yields a worldline entropy balance. Together with microscopic unitarity, the resulting fluctuation–dissipation relations ensure nonnegative entropy production.
We use this entropy balance, with the dissipative coefficients matched to low-frequency gravitational-wave absorption, to reproduce the leading-order tidal heating rate of a four-dimensional Schwarzschild black hole.

}

\begin{document}
\maketitle
\flushbottom

\newpage
\section{Introduction}
\label{sec:intro}

Worldline effective field theory (EFT) provides a universal framework for describing extended objects as point particles at long wavelengths, with applications ranging from atomic scales to astrophysical scales (see, e.g., Ref.~\cite{Burgess:2020tbq} for a textbook treatment). In the worldline effective action, the internal structure of an object is encoded in its couplings to external fields. For a macroscopic object, these couplings may depend on state variables such as temperature and chemical potential. Interactions with the external fields can, in turn, alter these variables and hence the object's subsequent response. This interplay motivates a unified description of the object's motion and the evolution of its internal state.

In this paper, we develop such a worldline EFT using the Schwinger--Keldysh (SK) formalism~\cite{Schwinger:1960qe,Keldysh:1964ud}, which accommodates both reversible dynamics and irreversible processes such as heating by external fields. To incorporate macroscopic state variables, we draw on the EFT of fluids~\cite{Dubovsky:2011sj,Crossley:2015evo,Blake:2017ris}. In a minimal realization, we parameterize the worldline using an internal clock of fixed normalization, thereby restricting reparameterization symmetry to rigid translations. The induced einbein, defined as the proper time per unit clock time, then becomes a physical state variable on which the effective couplings can depend. In local thermal equilibrium, it is proportional to the inverse temperature of the object. We also show how this symmetry-based construction can be extended to include additional state variables, such as the chemical potential of a charged object.

For illustration, we apply this framework to the tidal response and quadrupole fluctuations of compact objects in Einstein gravity. In the worldline EFT of compact binaries~\cite{Goldberger:2004jt,Goldberger:2022rqf}, the static tidal deformability of each object is encoded in local couplings to the spacetime curvature~\cite{Bini:2012gu,Hui:2020xxx}. For black holes, the two-point functions of the quadrupole operators govern both tidal absorption and the Hawking emission of low-frequency gravitons~\cite{Goldberger:2005cd,Goldberger:2020geb}. Tidal interactions can also alter the internal state of a compact object. For example, tidal absorption increases the mass of a Schwarzschild black hole~\cite{Goldberger:2005cd,Goldberger:2020wbx} and can change both the mass and angular momentum of a spinning black hole~\cite{Goldberger:2020fot}. In a neutron star binary, tidal heating can modify the stellar viscosity and thereby affect the subsequent tidal response~\cite{Ghosh:2023vrx,Kantor:2026dpj,Savic:2026cgy}. Our EFT captures this interplay by allowing both the tidal response coefficients and the noise strengths to evolve with the internal state of the object.

We begin our analysis in Sec.~\ref{sec:worldline-symmetry} by constructing a conservative worldline EFT for a neutral, spinless, isotropic compact object. We then explore its thermodynamic interpretation under the assumption of local thermal equilibrium. In particular, we extract the Helmholtz free energy from the worldline action and derive a first law that includes tidal work. We also show that the entropy is proportional to the Noether charge for rigid translations of the internal clock and is therefore conserved. When the static tidal couplings depend on temperature, the entropy acquires a tidal contribution. Varying the tidal fields at fixed entropy can then change the object's temperature and, with it, its intrinsic mass.\footnote{
This change in the intrinsic mass should be distinguished from the variation of the mass monopole due to deformation and interaction energies~\cite{Vines:2010ca,Vines:2011ud}. The latter can occur even for a constant tidal deformability.}
This reversible temperature change in turn affects the tidal response. For a purely gravito-electric tide, we show that the leading difference between the isentropic and isothermal quadrupole responses is cubic in the tidal field, with a coefficient fixed entirely by the heat capacity and the temperature dependence of the linear tidal coupling.
The connection between tidal response and equilibrium thermodynamics, previously explored in the context of black holes~\cite{Gilmore:2009ea,Cohen:2026pbv}, thus emerges naturally from our worldline EFT.

In Sec.~\ref{sec:SKEFT}, we extend the conservative worldline EFT to include dissipation and fluctuations using the SK formalism.\footnote{
A common approach to the tidal response of black holes is to integrate out internal degrees of freedom on the SK contour and express the resulting effective action in terms of correlation functions of worldline multipole operators (see, e.g., Refs.~\cite{Goldberger:2020wbx,Goldberger:2020fot,Ivanov:2022hlo,Glazer:2024eyi,Combaluzier--Szteinsznaider:2025eoc,Kobayashi:2025vgl,Ivanov:2026icp,Kobayashi:2026xqp}). Here we construct the local SK effective action directly from symmetry principles, retaining the induced einbein as a physical state variable.}
In analogy with the EFT of fluids~\cite{Crossley:2015evo,Harder:2015nxa,Jensen:2017kzi}, the two SK branches share a common internal clock. Crucially, we impose invariance only under simultaneous rigid translations of the clock on the two branches. Interactions between the branches can thus break the symmetry under independent rigid translations, allowing for entropy production. We construct the SK effective action for linear tidal response and Gaussian quadrupole fluctuations, with dissipative response and noise coefficients that can evolve with the internal state of the object. From this action, we derive the deterministic equations governing both the object's motion and the evolution of its internal state.

In Sec.~\ref{sec:dynamicalKMS}, we encode the assumption of local thermal equilibrium by imposing dynamical Kubo--Martin--Schwinger (KMS) symmetry on the SK action~\cite{Glorioso:2017fpd,Liu:2018kfw}. In the general SK action, the equilibrium internal energy and the static tidal response enter independently. Dynamical KMS symmetry requires them to follow from a common Helmholtz free energy, thereby reproducing the thermodynamic relation derived in Sec.~\ref{sec:worldline-symmetry}. It also yields the fluctuation--dissipation and Onsager relations. Furthermore, following the Noether-like construction of Refs.~\cite{Glorioso:2017fpd,Glorioso:2016gsa}, we extend the definition of worldline entropy in Sec.~\ref{sec:worldline-symmetry} to dissipative systems and derive a local entropy balance. We show that the fluctuation--dissipation relations and microscopic unitarity together ensure nonnegative entropy production along solutions of the deterministic equations of motion.

As a concrete application, we study tidal heating of a four-dimensional Schwarzschild black hole in Sec.~\ref{sec:schwarzschild-example}. By matching the EFT to black hole thermodynamics, we identify the equilibrium worldline entropy with the Bekenstein--Hawking entropy~\cite{Bekenstein:1973ur,Hawking:1974sw}. Since the static quadrupolar Love numbers vanish~\cite{Binnington:2009bb,Hui:2020xxx}, the reversible change in the intrinsic mass discussed in Sec.~\ref{sec:worldline-symmetry} is absent at this order. We determine the dissipative tidal response by matching to low-frequency gravitational-wave absorption~\cite{Goldberger:2005cd,Goldberger:2020wbx}. Combining the worldline entropy balance with the first law of black hole mechanics~\cite{Bardeen:1973gs}, we then recover the leading cycle-averaged rate of tidal mass growth obtained in black hole perturbation theory~\cite{Poisson:2004cw}.

\paragraph{Outline:}

We construct the conservative worldline EFT in Sec.~\ref{sec:worldline-symmetry}, extend it to include dissipation and fluctuations in Sec.~\ref{sec:SKEFT}, and study entropy production and tidal heating in Sec.~\ref{sec:dynamicalKMS}. We summarize our results and discuss future directions in Sec.~\ref{sec:conclusion}. In App.~\ref{app:worldlineU1}, we extend our framework to a charged compact object in Einstein--Maxwell theory and show how the chemical potential arises as an additional state variable.  Some technical details are collected in Appendices~\ref{app:relative-rotation} and~\ref{app:acceleration}.

\paragraph{Notation:}
We work in four spacetime dimensions with the mostly-plus metric signature $(-,+,+,+)$ and use natural units $c=\hbar=k_B=1$.
Greek indices denote spacetime components.
Parentheses and square brackets on indices denote symmetrization and antisymmetrization, respectively, with $A_{(ij)}\equiv\frac12(A_{ij}+A_{ji})$ and $A_{[ij]}\equiv\frac12(A_{ij}-A_{ji})$.
We denote the spacetime metric by $g_{\mu\nu}$ and its determinant by $g$.
Our convention for the Levi-Civita tensor is $\epsilon_{0123}=+\sqrt{-g}$.
The reduced Planck mass is defined by $M_{\mathrm{Pl}}=1/\sqrt{8\pi G_N}$, where $G_N$ is Newton's constant.

\section{Conservative worldline EFT with a dynamical internal state}
\label{sec:worldline-symmetry}

In this section, we extend the conventional worldline EFT to compact objects whose macroscopic internal state can evolve. In the standard description, the leading point-particle action contains a constant mass parameter, and curvature couplings encode finite-size effects~\cite{Goldberger:2004jt,Ivanov:2022hlo}. Motivated by the EFT of fluids~\cite{Dubovsky:2011sj,Liu:2018kfw}, we introduce an internal clock on the worldline. We fix the normalization of its time coordinate $\lambda$ and leave its origin arbitrary. This restricts worldline reparameterizations to rigid translations and allows the intrinsic mass and the tidal couplings to depend on a common state variable.

In Sec.~\ref{subsec:reparam-to-translation}, we introduce this symmetry structure and derive the intrinsic mass and the Noether charge associated with rigid translations. In Sec.~\ref{subsec:gravitational-tidal-effects}, we include conservative quadrupolar tidal interactions. When the tidal couplings depend on the internal state, a time-dependent tidal field can change the intrinsic mass reversibly while the full Noether charge remains conserved. In Sec.~\ref{subsec:thermodynamic-interpretation}, we relate this charge to the entropy of a thermal state and derive a first law that includes tidal work.

\subsection{Symmetries of worldline EFT}
\label{subsec:reparam-to-translation}

We consider a neutral, spinless, and isotropic compact object moving in a four-dimensional spacetime.
We assume that the characteristic size of the object is much smaller than the length scale over which the external gravitational field varies, so that finite-size effects can be systematically organized in a multipole expansion.
We first review the conventional worldline EFT, which respects arbitrary worldline reparameterizations. We then relax this symmetry to describe the evolution of the object's internal state. Throughout, we require the action to remain invariant under spacetime diffeomorphisms.

Let $X^\mu(\lambda)$ describe the timelike worldline of a particle of mass $m$ in a spacetime with metric $g_{\mu\nu}$, where $\lambda$ is a worldline coordinate. In the conventional worldline EFT, the action for a neutral point particle in curved spacetime is given by
\begin{align}
  S_{\mathrm{wl}}^{\rm pp}
  =-m\int \dd\tau
  =-m\int \dd\lambda\,b,
  \qquad
  b\equiv
  \sqrt{-g_{\mu\nu}(X)X'^{\mu}X'^{\nu}}
  =\frac{\dd\tau}{\dd\lambda},
  \label{eq:standard-point-particle-action}
\end{align}
where $\tau$ is proper time along the worldline, $b$ is an induced einbein, and a prime denotes a derivative with respect to the worldline coordinate $\lambda$.
The action is invariant under spacetime diffeomorphisms and orientation-preserving worldline reparameterizations $\lambda \to \tilde{\lambda}(\lambda)$.
In particular, the induced einbein $b$ is a gauge degree of freedom associated with the worldline reparameterization and therefore not physical.

\paragraph{Rigid translations and intrinsic mass.}
In the conventional worldline EFT, $\lambda$ is just an arbitrary worldline parameter. Here, we endow the worldline with a preferred, non-dynamical internal clock, whose time coordinate $\lambda$ has a fixed normalization and arbitrary origin. Accordingly, the worldline symmetry is reduced from arbitrary reparameterizations to rigid translations,
\begin{align}
  \lambda\longrightarrow\lambda+c,
  \label{eq:rigid-worldline-translation}
\end{align}
where $c$ is a constant. Then, the point-particle action~\eqref{eq:standard-point-particle-action} is generalized to
\begin{align}
  S_{\mathrm{wl}}
  =-\int \dd\lambda\,b f(b)
  =-\int \dd\tau\,f(b),
  \label{eq:dynamical-mass-action}
\end{align}
where $f(b)$ is a real function of the induced einbein $b$. With the normalization of the internal clock fixed, the induced einbein $b=\dd\tau/\dd\lambda$ acquires physical meaning and serves as a macroscopic variable characterizing the object's internal state. For thermal states, we show in Sec.~\ref{subsec:thermodynamic-interpretation} that $b$ is proportional to the inverse temperature and that $f(b)$ is the Helmholtz free energy in the absence of tidal fields.

The four-velocity and the canonical
momentum are
\begin{align}
  u^\mu\equiv\frac{\dd X^\mu}{\dd\tau}=\frac{X'^\mu}{b},
  \qquad
  p_\mu\equiv\frac{\partial L_\lambda}{\partial X'^\mu}
  =m(b)u_\mu,
  \label{eq:momentum-dynamical-mass}
\end{align}
where $L_\lambda$ denotes the worldline Lagrangian with respect to $\lambda$, given here by $L_\lambda=-bf(b)$, and we define the intrinsic mass $m(b)$ as
\begin{align}
    m(b)\equiv f(b)+bf_{,b}(b).
    \label{eq:dynamical-mass}
\end{align}
Here and below, a subscript ${}_{,b}$ denotes differentiation with respect to $b$. Note that the energy-momentum tensor takes the form
\begin{align}
\label{T_munu_conservative}
T_{\mu\nu}(x)=\int \dd\tau\, \frac{\delta^{(4)}(x-X(\lambda))}{\sqrt{-g(x)}}\,m(b)u_\mu u_\nu,
\end{align}
so that $m(b)$ indeed describes the state-dependent internal energy of the particle.

The rigid translation symmetry~\eqref{eq:rigid-worldline-translation} gives rise to a conserved Noether charge $Q_{\mathrm{rt}}$. With our sign convention, it is minus the worldline Hamiltonian:
\begin{align}
    Q_{\mathrm{rt}}\equiv L_\lambda-p_\mu X^{\prime\mu}
    =b^2f_{,b}.
    \label{eq:rigid-translation-charge}
\end{align}
For an isolated point-like particle, conservation of $Q_{\rm rt}$  implies that $b$ and hence $m(b)$ remain constant, provided that $\dd Q_{\mathrm{rt}}/\dd b\neq 0$. However, as we show next, conservative multipole interactions can contribute to $Q_{\rm rt}$, allowing the intrinsic mass $m(b)$ to evolve in response to external tidal fields while the total Noether charge $Q_{\mathrm{rt}}$ remains conserved.

\subsection{Conservative tidal interactions}
\label{subsec:gravitational-tidal-effects}
Building on the state-dependent action of the point-like particle~\eqref{eq:dynamical-mass-action} in the previous subsection, we now couple the compact object to Einstein gravity and include the leading parity-even quadrupolar interactions:
\begin{align}
  S&=\int \dd^4x\sqrt{-g}
      \,\frac{M_{\mathrm{Pl}}^2}{2}R+S_{\mathrm{wl}}^{\mathrm{tidal}},
  \label{eq:em-full-action}\qquad S_{\mathrm{wl}}^{\mathrm{tidal}}
  =\int \dd\tau {L}_{\mathrm{wl}},
\end{align}
where $R$ denotes the Ricci scalar and $L_\lambda=bL_{\mathrm{wl}}$. 
Here, the worldline Lagrangian $L_{\mathrm{wl}}$ including gravitational tidal interactions and respecting rigid translation symmetry \eqref{eq:rigid-worldline-translation} is given in terms of the Wilson coefficients $c_E(b)$ and $c_B(b)$ by
\begin{align}
      {L}_{\mathrm{wl}}
     &\equiv -f(b)+\frac{1}{2}c_E(b)E_{\mu\nu}(\lambda) E^{\mu\nu}(\lambda) + \frac{1}{2}c_B(b) B_{\mu\nu}(\lambda)B^{\mu\nu}(\lambda)
   .
  \label{eq:em-worldline-action}
\end{align}
Here, denoting the Weyl tensor by $C_{\mu\rho\nu\sigma}$\footnote{
In a vacuum EFT, Ricci curvature pulled back to the worldline, such as $R_{\mu\nu}u^\mu u^\nu$, can be removed by metric field redefinitions~\cite{Goldberger:2004jt}.
Therefore, we utilize the Weyl tensor to write down the EFT action.
}, we define its gravito-electric and gravito-magnetic parts, $E_{\mu\nu}$ and $B_{\mu\nu}$, as 
\begin{align}
   E_{\mu\nu}(\lambda)
  &\equiv C_{\mu\rho\nu\sigma}(X(\lambda))u^\rho(\lambda) u^\sigma(\lambda),\qquad
   B_{\mu\nu}(\lambda)\equiv {{}^\star C}_{\mu\rho\nu\sigma}(X(\lambda))u^\rho(\lambda) u^\sigma(\lambda),
  \label{eq:magnetic-weyl-tensor}
\end{align}
where $u^\mu$ is the four-velocity
defined in Eq.~\eqref{eq:momentum-dynamical-mass} and ${{}^\star C}_{\mu\rho\nu\sigma}\equiv\frac12\epsilon_{\mu\rho}{}^{\alpha\beta}C_{\alpha\beta\nu\sigma}$ is the Hodge dual of the Weyl tensor $C_{\mu\nu\rho\sigma}$.
Note that both $E_{\mu\nu}$ and $B_{\mu\nu}$ are symmetric, traceless, and orthogonal to $u^\mu$.

\paragraph{Local Lorentz frame and quadrupole moment.}

To study tidal effects, it is convenient to express the gravito-electric and gravito-magnetic parts of the Weyl tensor in a local Lorentz frame. For this, we introduce a vierbein $e^\mu_A(\lambda)$ on the worldline such that
\begin{align}
    g_{\mu\nu}(X(\lambda))\,e_{A}^\mu (\lambda)\,e_{B}^\nu(\lambda)=\eta_{AB},
    \qquad e_{0}^\mu(\lambda)=u^\mu(\lambda),
    \label{eq:in-out-local-frame}
\end{align}
where $A,B=0,1,2,3$ are local Lorentz indices and $i,j=1,2,3$ denote spatial components. $\eta_{AB}$ is the Minkowski metric. Note that the time direction is aligned with the worldline, so that the residual gauge symmetry is the local rotation of the spatial frame.

In this language, we define tidal tensors measured in the local Lorentz frame of the compact object as
\begin{align}\label{eq:in-out-tidal-frame-components}
\mathrm E_{ij}(\lambda)\equiv e^\mu_i(\lambda)\,e^\nu_j(\lambda)\,E_{\mu\nu}(\lambda),
\qquad
\mathrm B_{ij}(\lambda)\equiv e^\mu_i(\lambda)\,e^\nu_j(\lambda)\,B_{\mu\nu}(\lambda).
\end{align}
They are scalars and hence invariant under spacetime diffeomorphisms, while transforming as tensors under spatial-frame rotations. For later use, we denote the corresponding covariant derivative along the worldline by $D_\lambda\equiv D/D\lambda$. Its action on $\mathrm E_{ij}$ is given by
\begin{align}\label{eq:in-out-tidal-frame-derivative}
D_\lambda\mathrm E_{ij}
&=\frac{\dd\mathrm E_{ij}}{\dd\lambda}
  -\omega_\lambda{}^k{}_i\,\mathrm E_{kj}
  -\omega_\lambda{}^k{}_j\,\mathrm E_{ik},
\qquad
\omega_\lambda{}^k{}_i\equiv e^k{}_\mu \left(
\frac{\dd e^\mu_i}{\dd\lambda}+\frac{\dd X^\nu}{\dd\lambda}\Gamma^\mu_{\nu\rho} e_i^\rho
\right),
\end{align}
where $\Gamma^\mu_{\nu\rho}$ are the Christoffel symbols associated with the spacetime metric $g_{\mu\nu}$.
The same formula applies to $\mathrm B_{ij}$. Then, the quadrupole moments $\mathcal Q_E^{ij}$ and $\mathcal Q_B^{ij}$ that quantify linear response are defined through variation of $\mathrm E_{ij}$ and $\mathrm B_{ij}$ at fixed $b$ and $u^\mu$ as
\begin{align}
  \left.\delta S_{\mathrm{wl}}^{\mathrm{tidal}}\right|_{b,u^\mu}
  \equiv
  -\int \dd\tau\left(
     \mathcal Q_E^{ij}\,\delta \mathrm E_{ij}
    +\mathcal Q_B^{ij}\,\delta \mathrm B_{ij}
  \right)
  .
  \label{eq:tidal-response-definition}
\end{align}
This fixes the sign and normalization of $\mathcal{Q}_E^{ij}$ and $\mathcal{Q}_B^{ij}$ in our convention. The resulting response from the worldline action \eqref{eq:em-worldline-action} is given by
\begin{align}
  \mathcal Q_E^{ij}=-c_E(b) \mathrm E^{ij},
  \qquad
  \mathcal Q_B^{ij}=-c_B(b) \mathrm B^{ij}.
  \label{eq:induced-tidal-moments}
\end{align}
Operators involving $D_\lambda\mathrm E_{ij}$, $D_\lambda\mathrm B_{ij}$, or higher-order derivatives can give corrections to this conservative quadrupole response in the low-frequency expansion.

\paragraph{Worldline dynamics and state evolution.}

Next, we discuss the dynamics induced by the tidal interactions. For this, it is convenient to decompose the canonical momentum $p_\mu$ into the comoving energy $\varepsilon$ and the comoving momentum $p_{\perp\mu}$ as
\begin{align}
    p_\mu=\frac{\partial L_{\lambda}}{\partial X'^\mu}=\varepsilon u_\mu+p_{\perp\mu}
    \quad
    {\rm with}
    \quad
    u^\mu p_{\perp\mu}=0.
    \label{eq:tidal-momentum-decomposition}
\end{align}
In other words, we define $\varepsilon\equiv-u^\mu p_\mu$ and $p_{\perp\mu}\equiv\Delta_\mu{}^\nu p_\nu$, where $\Delta_\mu{}^\nu\equiv\delta_\mu{}^\nu+u_\mu u^\nu$ is the projector onto the spatial directions. An explicit form of the comoving energy $\varepsilon$ reads
\begin{align}
    \varepsilon
    &=m(b)-\frac12\bigl(c_E+bc_{E,b}\bigr)\mathrm E_{ij} \mathrm E^{ij}
    -\frac12\bigl(c_B+bc_{B,b}\bigr)\mathrm B_{ij} \mathrm B^{ij},
    \label{eq:tidal-dressed-energy}
\end{align}
which contains tidal contributions in addition to the intrinsic mass $m(b)= f(b)+bf_{,b}(b)$. Also, the comoving momentum $p_{\perp\mu}$ acquires nonzero contributions from tidal interactions:
\begin{align}
    p_{\perp\mu}
    &=2c_E(b)\Delta_\mu{}^\alpha
    E^{\rho\sigma}C_{\rho\alpha\sigma\beta}u^\beta
    +2c_B(b)\Delta_\mu{}^\alpha
    B^{\rho\sigma}{{}^\star C}_{\rho\alpha\sigma\beta}u^\beta.
    \label{eq:tidal-spatial-momentum}
\end{align}

Similarly, the rigid-translation Noether charge $Q_{\mathrm{rt}}$ in Eq.~\eqref{eq:rigid-translation-charge} acquires additional contributions from the tidal interactions and takes the form
\begin{align}
    Q_{\mathrm{rt}}
    =b^2\left(
        f_{,b}
        -\frac12c_{E,b}\mathrm E_{ij} \mathrm E^{ij}
        -\frac12c_{B,b}\mathrm B_{ij} \mathrm B^{ij}
    \right).
    \label{eq:tidal-material-charge}
\end{align}
Using its conservation law  together with Eq.~\eqref{eq:tidal-dressed-energy}, we obtain the evolution equations for the intrinsic mass $m$ and the comoving energy $\varepsilon$,
\begin{align}
    \dot m
    &=
    \frac{1}{2b}\frac{\dd}{\dd\tau}\left[
        b^2\left(c_{E,b}\mathrm E_{ij} \mathrm E^{ij}
        +c_{B,b}\mathrm B_{ij} \mathrm B^{ij}\right)
    \right],
    \label{eq:tidal-intrinsic-mass-evolution}\\
    \dot\varepsilon
    &=-\frac12c_E\frac{\dd}{\dd\tau}\left(\mathrm E_{ij} \mathrm E^{ij}\right)
    -\frac12c_B\frac{\dd}{\dd\tau}\left(\mathrm B_{ij} \mathrm B^{ij}\right),
    \label{eq:tidal-dressed-energy-evolution}
\end{align}
where a dot denotes differentiation with respect to proper time. We find that time-dependent tidal fields can change the intrinsic mass $m(b)$ while preserving the full Noether charge $Q_{\mathrm rt}$, provided that at least one of the tidal couplings depends on $b$. The comoving energy $\varepsilon$, on the other hand, can change through reversible tidal work even when both couplings are constant.

\subsection{Thermodynamic interpretation}
\label{subsec:thermodynamic-interpretation}

The conservative worldline EFT constructed above does not assume a thermal state.
Nevertheless, motivated by the thermodynamic interpretation of nondissipative fluid EFTs~\cite{Dubovsky:2011sj}, we examine whether the worldline Lagrangian admits a similar interpretation.
We first consider identifying minus the Lagrangian per unit proper time with a candidate Helmholtz free energy,
\begin{align}
    F_{\mathrm H}(b,\mathrm E_{ij},\mathrm B_{ij})
    \equiv -L_{\mathrm{wl}}
    =f(b)
    -\frac12c_E(b)\mathrm E_{ij} \mathrm E^{ij}
    -\frac12c_B(b)\mathrm B_{ij} \mathrm B^{ij}.
    \label{eq:helmholtz-identification}
\end{align}
Using Eq.~\eqref{eq:tidal-dressed-energy}, we find
\begin{align}
    \varepsilon
    =F_{\mathrm H}
    +b\left(\frac{\partial F_{\mathrm H}}{\partial b}\right)_{\mathrm E_{ij},\mathrm B_{ij}}.
    \label{eq:internal-energy-from-free-energy}
\end{align}
If we interpret the comoving energy $\varepsilon$ as the object's internal energy\footnote{
Indeed, the variation $\delta_g$ of the worldline action $S_{\mathrm{wl}}^{\mathrm{tidal}}$ with respect to the metric $g_{\mu\nu}$ is given by
\begin{align}
\delta_g S_{\mathrm{wl}}^{\mathrm{tidal}}=\frac{1}{2}\int \dd\tau
\left[
\varepsilon u^\mu u^\nu\delta g_{\mu\nu}
+c_E(b)\delta_g(\mathrm E_{ij} \mathrm E^{ij})
+c_B(b)\delta_g(\mathrm B_{ij} \mathrm B^{ij})
\right].
\end{align}
At fixed $\mathrm E_{ij}$ and $\mathrm B_{ij}$, the metric variation thus takes the same form as that of a point particle of mass $\varepsilon$. This supports the interpretation of $\varepsilon$ as the internal energy.
},
this relation has the same structure as the thermodynamic relation between the internal energy and the Helmholtz free energy.
It therefore motivates us to identify the second term with the product of temperature and entropy.

To make this interpretation explicit, we introduce a positive constant $\beta_0$ setting the reference inverse-temperature scale and define
\begin{align}
    \beta(\lambda)\equiv\beta_0b(\lambda),
    \qquad
    T(\lambda)\equiv\frac{1}{\beta_0 b(\lambda)}
    .
    \label{eq:temperature-einbein-identification}
\end{align}
For a thermal state, $\beta_0$ can be associated with the imaginary-time periodicity of the preferred internal clock $\lambda$, while $\beta$ gives the corresponding local proper-time period.
The worldline entropy is then proportional to the conserved charge for rigid translations,

\begin{align}
    \mathcal S_{\mathrm{wl}}
    =
    -\left(\frac{\partial F_{\mathrm H}}{\partial T}\right)_{\mathrm E_{ij},\mathrm B_{ij}}=\beta_0b^2
    \left(\frac{\partial F_{\mathrm H}}{\partial b}\right)_{\mathrm E_{ij},\mathrm B_{ij}}
    =\beta_0Q_{\mathrm{rt}}.
    \label{eq:worldline-entropy}
\end{align}
Consequently, Eq.~\eqref{eq:internal-energy-from-free-energy} takes the standard thermodynamic form
\begin{align}
    \varepsilon=F_{\mathrm H}+T\mathcal S_{\mathrm{wl}}.
\end{align}
The internal energy defined in this way includes the conservative interaction with the tidal fields.

The differential of the free energy satisfies
\begin{align}
    \dd F_{\mathrm H}
    =-\mathcal S_{\mathrm{wl}}\,\dd T
    +\mathcal Q_E^{ij}\dd\mathrm E_{ij}
    +\mathcal Q_B^{ij}\dd\mathrm B_{ij},
\end{align}
where the induced quadrupole moments are given by Eq.~\eqref{eq:induced-tidal-moments}.
We therefore obtain
\begin{align}
    \dd\varepsilon
    =T\,\dd\mathcal S_{\mathrm{wl}}
    +\mathcal Q_E^{ij}\dd\mathrm E_{ij}
    +\mathcal Q_B^{ij}\dd\mathrm B_{ij},
    \label{eq:worldline-first-law}
\end{align}
which is the first-law relation including the tidal fields.
Furthermore, conservation of the rigid-translation charge implies entropy conservation:
\begin{align}
    \frac{\dd\mathcal S_{\mathrm{wl}}}{\dd\tau}=0.
    \label{eq:adiabatic-worldline-entropy}
\end{align}
For a thermal state, the conservative evolution is thus isentropic even when the tidal fields vary in time. In fact, substituting Eq.~\eqref{eq:induced-tidal-moments} into the first law~\eqref{eq:worldline-first-law} at fixed entropy reproduces Eq.~\eqref{eq:tidal-dressed-energy-evolution}.

The identification of $\beta_0$ with the imaginary-time period of the internal clock and the interpretation of $F_{\mathrm H}$ as the Helmholtz free energy require a thermal state and do not follow from rigid translation symmetry alone. The constitutive functions must also be determined by matching to the underlying microscopic theory. In Sec.~\ref{sec:dynamicalKMS}, we impose dynamical KMS symmetry on the SK worldline EFT constructed in Sec.~\ref{sec:SKEFT} and derive the entropy balance in the presence of dissipation.

\paragraph{Reversible temperature changes and tidal response.}
Even at fixed entropy, the temperature of the compact object can vary as the tidal fields change. This follows from the fact that the tidal fields themselves contribute to the entropy whenever the tidal couplings depend on temperature. To illustrate this effect, let us consider a purely gravito-electric tidal field and write $\mathrm E^2\equiv\mathrm E_{ij}\mathrm E^{ij}$. Suppose that the object is initially in thermal equilibrium at temperature $T_0$ in the absence of tidal fields. As the tidal field is turned on quasistatically at fixed entropy, Eqs.~\eqref{eq:helmholtz-identification} and~\eqref{eq:worldline-entropy} give
\begin{align}
    0=\delta\mathcal S_{\mathrm{wl}}
    &=\frac{C_0}{T_0}\delta T
    +\frac12 c_{E,T}\mathrm E^2
    +O(\mathrm E^3),
    \nonumber\\
    \frac{\delta T}{T_0}
    &=-\frac{c_{E,T}}{2C_0}\mathrm E^2
    +O(\mathrm E^3),
    \label{eq:reversible-tidal-temperature}
\end{align}
where $C_0\equiv(\partial m/\partial T)_{T_0}$ is the heat capacity in the absence of tidal fields and $c_{E,T}\equiv(\partial c_E/\partial T)_{T_0}$. For $C_0>0$ and $c_E(T_0)>0$, an object that becomes more deformable at higher temperatures cools as the tidal field grows, whereas an object that becomes less deformable heats up.
Both processes are reversible.

This temperature change raises the question of whether the tidal response computed at fixed temperature also describes a thermally isolated object. To address this question, we compare the isentropic and isothermal responses to the same tidal field, starting from the same equilibrium state. Since the temperature change in Eq.~\eqref{eq:reversible-tidal-temperature} is quadratic in the tidal field, the two responses agree through quadratic order. Their leading difference arises from the temperature dependence of the linear tidal coupling in Eq.~\eqref{eq:induced-tidal-moments},
\begin{align}
    \left.\mathcal Q_E^{ij}\right|_{\mathcal S_{\mathrm{wl}}}
    -\left.\mathcal Q_E^{ij}\right|_T
    &=-c_{E,T}\,\delta T\,\mathrm E^{ij}
    + O(\mathrm E^4)
    \nonumber\\
    &=\frac{T_0}{2C_0}c_{E,T}^2\,\mathrm E^2\mathrm E^{ij}
    +O(\mathrm E^4),
    \label{eq:isentropic-isothermal-response}
\end{align}
where the vertical bars indicate that the worldline entropy $\mathcal S_{\mathrm{wl}}$ and the temperature $T$ are held fixed at their respective initial values. Although the individual cubic responses depend on higher-order tidal couplings, these contributions cancel in their difference at this order. Thus, the difference between the two cubic responses is completely determined by the heat capacity and the temperature dependence of the linear tidal coupling. To see how this effect modifies the magnitude of the tidal deformation, we use $\left.\mathcal Q_E^{ij}\right|_T=-c_E(T_0)\mathrm E^{ij}+\mathcal O(\mathrm E^2)$ to rewrite Eq.~\eqref{eq:isentropic-isothermal-response} for $c_E(T_0)\neq 0$ as
\begin{align}
    \left.\mathcal Q_E^{ij}\right|_{\mathcal S_{\mathrm{wl}}}
    &=\left(1-\frac{T_0c_{E,T}^2}{2C_0c_E(T_0)}\mathrm E^2\right)
    \left.\mathcal Q_E^{ij}\right|_T
    + O(\mathrm E^4)\,.
    \label{eq:isentropic-tidal-deformation}
\end{align}
Thus, for $C_0>0$ and $c_E(T_0)>0$, the reversible temperature change suppresses the tidal deformation relative to the isothermal case, irrespective of whether the object cools or heats up.

In an inspiraling binary, the gradual increase in the tidal field strength can induce a secular change in the internal temperature even in the absence of tidal dissipation. The relative importance of radiative cooling and tidal heating in the thermal evolution of detached double white dwarf binaries has been investigated in Refs.~\cite{fuller2013dynamical,Scherbak:2024dgf,McNeill:2025mhs}. It would be interesting to investigate how the reversible contribution derived above compares with these effects.

\section{Construction of the Schwinger--Keldysh worldline EFT}
\label{sec:SKEFT}

The SK formalism provides a systematic framework for incorporating dissipation into an effective field theory. In this section, we use this formalism to extend the conservative worldline EFT of Sec.~\ref{sec:worldline-symmetry}, in which the mass and tidal couplings depend on the internal state of the compact object. The resulting SK action describes both the dissipative tidal response and the fluctuations of the quadrupole moments.
In Sec.~\ref{subsec:sk-formalism}, we review the SK formalism and the consistency conditions implied by microscopic unitarity.
In Sec.~\ref{subsec:local-frame-in-SK}, we specify the symmetries of the SK worldline EFT and construct the corresponding covariant building blocks.
In Sec.~\ref{subsec:dissipative-eft}, we use these building blocks to construct the SK worldline action.
In Sec.~\ref{subsec:DEoM}, we derive the deterministic equations of motion.

\subsection{General structure of the SK effective action}
\label{subsec:sk-formalism}

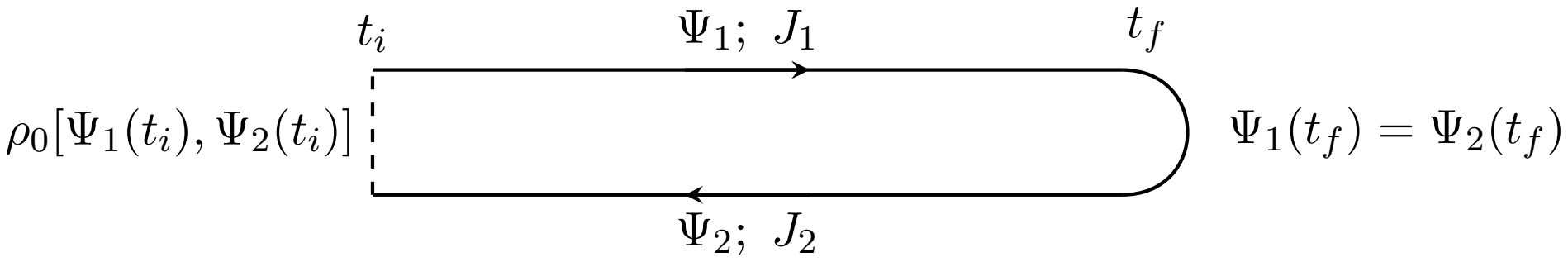
\begin{figure}[t]
    \centering
    \begin{tikzpicture}[thick, >=stealth]
        \draw (0,1) -- (6,1);
        \draw[->] (2.5,1) -- (3.5,1);
        \draw (0,0) -- (6,0);
        \draw[->] (3.5,0) -- (2.5,0);
        \draw (6,1)
          .. controls (6.7,1) and (6.7,0) ..
          (6,0);
        \draw[dashed] (0,0) -- (0,1);
        \node[left] at (0,0.5) {$\rho_0[\Psi_1(t_i), \Psi_2(t_i)]$};
        \node[above] at (3,1) {$\Psi_1;\ J_1$};
        \node[below] at (3,0) {$\Psi_2;\ J_2$};
        \node[above] at (0,1) {$t_i$};
        \node[above] at (6.2,1) {$t_f$};
        \node[right] at (6.7,0.5){$\Psi_1(t_f) =\Psi_2(t_f) $};
    \end{tikzpicture}
    \caption{
        The SK closed time contour and the associated doubled fields. The upper branch, which carries the field $\Psi_1$ and the source $J_1$, describes forward time evolution; the lower branch, which carries the field $\Psi_2$ and the source $J_2$, describes backward time evolution. 
        The dashed line at $t_i$ represents the initial density-matrix weight, while the two branches are joined at $t_f$.
    }
    \label{fig:sk-contour}
\end{figure}

\paragraph{Generating functional and SK effective action.}
First, let us introduce the SK formalism for describing the real-time evolution of a quantum system from an initial density operator $\rho_0$. We denote the microscopic fields by $\Psi$ and take $\Tr\rho_0=1$. The density operator evolves from $\rho_0$ at the initial time $t_i$ to $U(t_f,t_i)\rho_0 U^\dagger(t_f,t_i)$ at a final time $t_f$, where $U(t_f,t_i)$ is the time-evolution operator. In the path integral, $U$ corresponds to the forward branch from $t_i$ to $t_f$ and $U^\dagger$ to the backward branch from $t_f$ to $t_i$, as shown in Fig.~\ref{fig:sk-contour}.
We couple the observables of interest to independent external sources $J_1$ and $J_2$ on the forward and backward branches, respectively. The SK generating functional is then defined by
\begin{align}
    Z[J_1,J_2]
    \equiv
    \Tr\left[
        U_{J_1}(t_f,t_i)\rho_0
        U_{J_2}^\dagger(t_f,t_i)
    \right],
    \label{eq:sk-generating-functional}
\end{align}
where $U_J(t_f,t_i)$ is the unitary evolution operator from $t_i$ to $t_f$ in the presence of the source $J$.
Denoting the microscopic fields on the two branches by $\Psi_1$ and $\Psi_2$, we can write the same generating functional as a path integral,
\begin{align}
    Z[J_1,J_2]
    =\int \mathcal D\Psi_1\,\mathcal D\Psi_2\,
    \langle\Psi_1(t_i)|\rho_0|\Psi_2(t_i)\rangle\,
    e^{iS[\Psi_1;J_1]-iS[\Psi_2;J_2]}.
    \label{eq:sk-microscopic-path-integral}
\end{align}
Here, $S[\Psi;J]$ is the microscopic action including the coupling to $J$.
At the final time $t_f$, we identify the fields on the two branches and integrate over their common final configuration to implement the trace.

For an effective description of a compact object, we retain the worldline embedding $X^\mu$ and the spacetime metric $g_{\mu\nu}$ as the dynamical variables at long wavelengths, collectively denoted by $\Phi\equiv\{X^\mu,g_{\mu\nu}\}$. We take the external sources to couple only to observables constructed from $\Phi$. Integrating out the remaining degrees of freedom, including the internal modes of the compact object responsible for its tidal response, gives the SK effective action for $\Phi$:
\begin{align}
    Z[J_1,J_2]
    =\int_{\rho_0}\mathcal D\Phi_1\,\mathcal D\Phi_2\,
    e^{iS_{\mathrm{SK}}[\Phi_1,\Phi_2;J_1,J_2]},
    \label{eq:sk-effective-generating-functional}
\end{align}
where the subscript $\rho_0$ denotes the initial-state prescription inherited from the microscopic path integral in Eq.~\eqref{eq:sk-microscopic-path-integral}. Note that the effective action itself can also depend on the initial state.
We can organize the effective action as
\begin{align}
    S_{\mathrm{SK}}[\Phi_1,\Phi_2;J_1,J_2]
    &=S_{\mathrm{cons}}[\Phi_1]-S_{\mathrm{cons}}[\Phi_2]
      +S_{\mathrm{mix}}[\Phi_1,\Phi_2]
    \nonumber\\
    &\quad+S_{\mathrm{src}}[\Phi_1;J_1]-S_{\mathrm{src}}[\Phi_2;J_2],
    \label{S_SK_schematic}
\end{align}
where $S_{\mathrm{src}}[\Phi;J]$ is a source term defined such that $S_{\mathrm{src}}[\Phi;0]=0$.
The conservative action $S_{\mathrm{cons}}$ contains the Einstein--Hilbert action and the worldline action of Sec.~\ref{sec:worldline-symmetry}, including the tidal interactions in Eq.~\eqref{eq:em-worldline-action}. Integrating out the internal degrees of freedom also generates a mixed term $S_{\mathrm{mix}}$ that couples the two branches and describes dissipative tidal response and quadrupole fluctuations.

\paragraph{$r$-$a$ basis and consistency conditions.}

The $r$-$a$ basis is convenient for distinguishing the terms in the SK action that govern deterministic evolution from those that describe fluctuations. We define the average field $\Phi_r$ and the difference field $\Phi_a$ by
\begin{align}
    \Phi_r\equiv\frac{\Phi_1+\Phi_2}{2},
    \qquad
    \Phi_a\equiv\Phi_1-\Phi_2.
    \label{eq:sk-ra-variables}
\end{align}
We henceforth denote the average field $\Phi_r$ by $\Phi$.
In the following, we set the external sources to zero and define the source-free SK action by
\begin{align}
    S_{\mathrm{SK}}[\Phi,\Phi_a]
    \equiv
    S_{\mathrm{SK}}\left[
        \Phi+\frac12\Phi_a,
        \Phi-\frac12\Phi_a;0,0
    \right].
    \label{eq:sk-source-free-ra-action}
\end{align}
All subsequent consistency conditions and equations of motion refer to this source-free action.

Microscopic unitarity, together with the normalization, Hermiticity, and positivity of the density matrix, imposes the following consistency conditions~\cite{Crossley:2015evo,Liu:2018kfw}:
\begin{align}
    S_{\mathrm{SK}}[\Phi,0]&=0,
    \label{eq:sk-normalization}\\
    S_{\mathrm{SK}}[\Phi,\Phi_a]^*
    &=-S_{\mathrm{SK}}[\Phi,-\Phi_a],
    \label{eq:sk-reality}\\
    \operatorname{Im}S_{\mathrm{SK}}[\Phi,\Phi_a]&\geq0.
    \label{eq:sk-positivity}
\end{align}
The first condition excludes terms independent of the difference fields, while the second requires coefficients of odd and even powers of real difference fields to be real and purely imaginary, respectively.
The last condition constrains the imaginary part of the effective action.

\paragraph{Equations of motion and Gaussian noise.}
Only the terms linear in $\Phi_a$ contribute to the deterministic equations of motion, which we obtain by varying the SK action with respect to $\Phi_a$ and then setting it to zero. The terms quadratic in $\Phi_a$ are imaginary and determine the covariance of the Gaussian noise.

For now, we treat the coefficients in the expansion in $\Phi_a$ as general functionals of the average fields $\Phi$. We construct the worldline action explicitly in Sec.~\ref{subsec:dissipative-eft}. We write the difference fields as $\Phi_a^I(z)$, with repeated field indices $I,J$ summed over the components of the worldline embedding $X^\mu$ and the spacetime metric $g_{\mu\nu}$. For the worldline embedding, $z=\lambda$ denotes the worldline parameter and $\dd z$ stands for $\dd\lambda$. For the metric, $z=x$ denotes a spacetime point with coordinates $(x^0,x^1,x^2,x^3)$, and $\dd z$ stands for the coordinate measure $\dd^4x$. Through quadratic order in $\Phi_a$, the SK action takes the form
\begin{align}
    S_{\mathrm{SK}}[\Phi,\Phi_a]
    ={}&
    \int \dd z\,
    \Phi_a^I(z)F_I[\Phi](z)
    \nonumber\\
    &+\frac{i}{2}
    \int \dd z\,\dd z'\,
    \Phi_a^I(z)
    N_{IJ}[\Phi](z,z')
    \Phi_a^J(z')
    +O(\Phi_a^3),
    \label{eq:sk-ra-expansion}
\end{align}
where $F_I[\Phi]$ contains both the conservative equations of motion and the effects of the integrated-out internal degrees of freedom. The real symmetric kernel $N_{IJ}[\Phi](z,z')$ describes Gaussian fluctuations and is positive semidefinite by Eq.~\eqref{eq:sk-positivity}. Varying the SK action with respect to $\Phi_a^I(z)$ and subsequently setting the difference fields to zero gives the deterministic equations,
\begin{align}
    F_I[\Phi](z)=0.
    \label{eq:sk-deterministic-eom}
\end{align}

The quadratic imaginary term also admits a stochastic representation. Using a Hubbard--Stratonovich transformation, we write
\begin{align}
    &\exp\left[
        -\frac12
        \int \dd z\,\dd z'\,
        \Phi_a^I(z)
        N_{IJ}[\Phi](z,z')
        \Phi_a^J(z')
    \right]
    \nonumber\\
    &\qquad=
    \int\mathcal D\xi\,
    \mathcal P[\xi;\Phi]\,
    \exp\left[
        -i\int \dd z\,
        \Phi_a^I(z)\xi_I(z)
    \right],
    \label{eq:sk-hubbard-stratonovich}
\end{align}
where $\xi_I(z)$ are auxiliary fields representing Gaussian stochastic sources. Their probability weight is
\begin{align}
    \mathcal P[\xi;\Phi]
    =\frac{1}{\mathcal Z_N[\Phi]}
    \exp\left[
        -\frac12
        \int \dd z\,\dd z'\,
        \xi_I(z)
        (N^{-1})^{IJ}[\Phi](z,z')
        \xi_J(z')
    \right],
    \label{eq:sk-noise-weight}
\end{align}
where $\mathcal Z_N[\Phi]$ ensures the normalization $\int\mathcal D\xi\,\mathcal P[\xi;\Phi]=1$. For a degenerate noise kernel, the Gaussian measure is supported on the nonzero-noise subspace, and $N^{-1}$ is defined on that subspace. The auxiliary fields $\xi_I(z)$ introduce no additional microscopic degrees of freedom. At this quadratic order, integration over the difference fields formally yields
\begin{align}
    F_I[\Phi](z)=\xi_I(z).
    \label{eq:sk-langevin-equation}
\end{align}
For any functional $\mathcal O[\xi]$, we define the noise average at fixed $\Phi$ by
\begin{align}
    \langle\mathcal O[\xi]\rangle_\xi
    \equiv
    \int\mathcal D\xi\,
    \mathcal P[\xi;\Phi]\,
    \mathcal O[\xi].
    \label{eq:sk-noise-average}
\end{align}
The Gaussian distribution satisfies
\begin{align}
    \langle\xi_I(z)\rangle_\xi=0,
    \qquad
    \langle\xi_I(z)\xi_J(z')\rangle_\xi
    =N_{IJ}[\Phi](z,z').
    \label{eq:sk-noise-correlation}
\end{align}
The SK action thus encodes both the deterministic equations of motion and the noise covariance. In what follows, we construct the covariant worldline action as an expansion in the difference fields and use it to study tidal dissipation and quadrupole fluctuations without solving for individual stochastic trajectories.

\subsection{Symmetry principle and covariant building blocks}
\label{subsec:local-frame-in-SK}

We now extend the conservative worldline EFT of Sec.~\ref{sec:worldline-symmetry} to include dissipation. We first specify the dynamical variables on the two SK branches and the symmetries we impose on the 
SK worldline effective action. We then construct covariant building blocks for its expansion in powers of the difference fields.

\subsubsection{Dynamical variables and symmetries }
\label{subsub:symmetries}

Recall that the conservative worldline action of Sec.~\ref{sec:worldline-symmetry} was constructed from the worldline embedding $X^\mu$ and the spacetime metric $g_{\mu\nu}$, respecting spacetime diffeomorphisms and rigid translations of the preferred internal clock. To express the tidal tensors in the object's local rest frame, we introduced a vierbein $e^\mu_A$ on the worldline and aligned its time direction with the four-velocity, $e^\mu_0=u^\mu$. The spatial frame $e^\mu_i$ is then defined up to local $SO(3)$ rotations along the worldline.

In the SK formalism, the path-integral variables are doubled. On each branch $s=1,2$, we denote the spacetime metric, worldline embedding, and spatial frame by
\begin{align}
\label{doubled-variables}
g_{s\mu\nu}(x),
\qquad
X_s^\mu(\lambda),
\qquad
e_{si}^\mu(\lambda).
\end{align}
Note that the two worldlines are parameterized by the same clock coordinate $\lambda$. On each branch, we again align the time direction of the vierbein with the four-velocity by setting
\begin{align}
\label{doubled-vierbein}
e_{s0}^\mu=u_s^\mu
\qquad
{\rm with}
\qquad
u_s^\mu\equiv \frac{X_s'^\mu}{b_s},
\qquad
b_s(\lambda)\equiv\sqrt{-g_{s\mu\nu}(X_s)X_s^{\prime\mu}X_s^{\prime\nu}}.
\end{align}
We impose the following three symmetries on the SK worldline effective action.

\begin{enumerate}[leftmargin=10mm]

\item[\bf 1.]  {\bf Rigid worldline translations}

Assuming that the dynamics is independent of the choice of clock origin, we require invariance under the rigid worldline translation,
\begin{align}
\label{rigid_SK}
\tilde{X}_s^\mu(\lambda)=X_s^\mu(\lambda-c)
,
\qquad
\tilde{e}_{si}^\mu(\lambda)
=e_{si}^\mu(\lambda-c).
\end{align}
Note that both branches are shifted by the same constant $c$.

\item[\bf 2.] {\bf Doubled spacetime diffeomorphisms}

Under the spacetime diffeomorphism acting on each branch $s=1,2$, the metric $g_{s\mu\nu}$ transforms as
\begin{align}
\tilde{g}_{s\mu\nu}(\tilde{x}_s)&=\frac{\partial x^\alpha}{\partial \tilde{x}_s^\mu}\frac{\partial x^\beta}{\partial \tilde{x}_s^\nu}\,g_{s\alpha\beta}(x)
\qquad
{\rm with}
\qquad
\tilde{x}_s^\mu=x^\mu-\xi_s^\mu(x),
\label{doubled-diffs_g}
\end{align}
where $\xi_s^\mu(x)$ are the transformation parameters. Similarly, the worldline embedding $X_s^\mu$ and the local spatial frame $e_{si}^\mu$ transform as
\begin{align}
\tilde{X}_s^\mu(\lambda)=X_s^\mu(\lambda)-\xi_s^\mu(X_s(\lambda)),
\qquad
\tilde{e}_{si}^\mu(\lambda)=\left.\frac{\partial \tilde{x}_s^\mu}{\partial x^\nu}\right|_{x=X_s(\lambda)}e_{si}^\nu(\lambda).
\label{doubled-diffs_X}
\end{align}
Since spacetime diffeomorphisms are local gauge redundancies on each branch, we require the SK effective action to be invariant under the doubled diffeomorphisms that act on the two branches independently~\cite{Lau:2024mqm}.

\item[\bf 3.]  {\bf Doubled local spatial-frame rotations}

With the time direction of the vierbein fixed by $e_{s0}^\mu=u_s^\mu$, a local rotation acts on the spatial frame as
\begin{align}
    \tilde{e}_{si}^\mu(\lambda) =\left(O_s(\lambda)\right)_i{}^j e_{sj}^\mu(\lambda),
    \qquad O_s(\lambda)\in SO(3).
    \label{eq:sk-branch-frame-rotation}
\end{align}
Since spatial-frame rotations are gauge redundancies on each branch, we require invariance under independent rotations $O_1(\lambda)$ and $O_2(\lambda)$.

\end{enumerate}
It is worthwhile noting that the rigid worldline translation symmetry of the SK effective action~\eqref{S_SK_schematic} is enhanced when $S_{\mathrm{mix}}=0$, since the two copies of the conservative action admit rigid worldline translations acting independently on the two branches. The associated Noether charge $Q_{\mathrm{rt}}$ is then conserved on each branch, implying conservation of the worldline entropy~\eqref{eq:worldline-entropy} for thermal states. On the other hand, the mixed term $S_{\mathrm{mix}}$ generically breaks this doubled translation symmetry down to the diagonal subgroup~\eqref{rigid_SK}~\cite{Hongo:2018ant, Hongo:2019qhi}. This allows for irreversible evolution with entropy production, as we show in Sec.~\ref{subsec:entropy-production}.

\subsubsection{Implementation of symmetries}
\label{subsubsec:implementation}

To implement the required symmetries, we first construct worldline quantities that are invariant under the doubled spacetime diffeomorphisms. A simple but useful fact is that a spacetime scalar on branch $s$ provides such an invariant when evaluated at $X_s^\mu(\lambda)$, since the field and the worldline embedding transform together. More explicitly, for a scalar field $\phi_s(x)$, we have
\begin{align}
\tilde{\phi}_s(\tilde{X}_s(\lambda))=\tilde{\phi}_s(X_s(\lambda)-\xi_s(X_s(\lambda)))=\phi_s(X_s(\lambda)).
\end{align}
The induced einbein $b_s$ defined in Eq.~\eqref{doubled-vierbein} is likewise invariant and serves as the state variable on branch $s$. We can also construct invariant quantities from a spacetime tensor evaluated at $X_s(\lambda)$ by projecting all its spacetime indices onto the local frame defined by $u_s^\mu$ and $e_{si}^\mu$. In particular, following Eqs.~\eqref{eq:magnetic-weyl-tensor} and~\eqref{eq:in-out-tidal-frame-components}, we define the electric and magnetic tidal components on branch $s$ by
\begin{align}
\mathrm E_{sij}(\lambda)&\equiv e_{si}^\mu(\lambda) e_{sj}^\nu(\lambda) \,C_{s\mu\rho\nu\sigma}(X_s(\lambda))\,u_s^\rho(\lambda)u_s^\sigma(\lambda),
\label{eq:Esij}
\\
\mathrm B_{sij}(\lambda)&\equiv e_{si}^\mu(\lambda) e_{sj}^\nu(\lambda) \,{{}^\star C}_{s\mu\rho\nu\sigma}(X_s(\lambda))\,u_s^\rho(\lambda)u_s^\sigma(\lambda),
\label{eq:Bsij}
\end{align}
where $C_{s\mu\nu\rho\sigma}$ is the Weyl tensor of $g_{s\mu\nu}$. These tidal components are invariant under the doubled spacetime diffeomorphisms and transform as rank-two tensors under local rotations of the spatial frame on branch $s$.

We next turn to the doubled local spatial-frame rotations. To contract spatial indices across the two branches, we need to specify how their spatial frames are compared at equal $\lambda$. We use the independent rotations $O_1(\lambda)$ and $O_2(\lambda)$ in Eq.~\eqref{eq:sk-branch-frame-rotation} to set
\begin{align}
\omega_{1,ij}(\lambda)=\omega_{2,ij}(\lambda)\equiv \omega_{ij}(\lambda)
,
\qquad
\omega_{s,ij}
\equiv e_{si\mu}
\left(
\frac{\dd e^\mu_{sj}}{\dd\lambda}+\frac{\dd X_s^\nu}{\dd\lambda}\Gamma^\mu_{\nu\rho}[g_s] e_{sj}^\rho
\right),
\label{eq:sk-branch-frame-connection}
\end{align}
where the spatial-frame connection $\omega_{s,ij}$ on branch $s$ is defined as in Eq.~\eqref{eq:in-out-tidal-frame-derivative} and the Christoffel symbols $\Gamma^\mu_{\nu\rho}[g_s]$ of the metric $g_{s\mu\nu}$ are evaluated at $X_s(\lambda)$. We fix the remaining relative orientation of the two frames so that axes with the same spatial label $i$ are identified for all $\lambda$. Since the two spatial-frame connections agree, this identification is compatible with parallel transport along the respective worldlines.

In this common spatial frame, the residual gauge freedom consists of simultaneous local rotations $O_1(\lambda)=O_2(\lambda)$. We can then form invariants such as $\mathrm E_{1ij}\mathrm E_2^{ij}$ by contracting spatial indices across the two branches.  Also, the common connection $\omega_{ij}(\lambda)$ defines the same covariant worldline derivative $D_\lambda$ for both branches. For the
electric tidal components $\mathrm E_{sij}$, this gives
\begin{align}
\label{co-dev_common}
D_\lambda\mathrm E_{sij}
&=\frac{\dd\mathrm E_{sij}}{\dd\lambda}
  -\omega^k{}_{i}\,\mathrm E_{skj}
  -\omega^k{}_{j}\,\mathrm E_{sik},
\end{align}
and similarly for the magnetic components $\mathrm B_{sij}$.\footnote{
For explicit calculations, it is convenient to use the residual $SO(3)$ gauge symmetry to set $\omega_{ij}=0$ along the worldline, leaving only simultaneous rigid rotations of the two spatial frames. In this gauge, $D_\lambda$ reduces to $\dd/\dd\lambda$ when acting on spatial-frame components.
}

Finally, we implement the rigid worldline translation by taking the worldline Lagrangian to have no explicit dependence on $\lambda$.

\subsubsection{Covariant building blocks in the \texorpdfstring{$r$-$a$}{r-a} basis}

As reviewed in Sec.~\ref{subsec:sk-formalism}, the SK effective action vanishes when the fields on the two branches are equal, so its expansion in the difference fields starts at first order. The SK reality condition further implies that odd-order terms are real and even-order terms are purely imaginary. To organize this expansion, we define the averages and differences of the covariant worldline quantities at equal $\lambda$ by
\begin{align}
    b(\lambda)&\equiv\frac{b_1(\lambda)+b_2(\lambda)}{2},
    &\qquad
    b_a(\lambda)&\equiv b_1(\lambda)-b_2(\lambda),
    \label{eq:sk-einbein-ra}
    \\
    \mathrm E_{ij}(\lambda)&\equiv\frac{\mathrm E_{1ij}(\lambda)+\mathrm E_{2ij}(\lambda)}{2},
    &\qquad
    \mathrm E_{a,ij}(\lambda)&\equiv\mathrm E_{1ij}(\lambda)-\mathrm E_{2ij}(\lambda),
    \label{eq:sk-electric-ra}
    \\
    \mathrm B_{ij}(\lambda)&\equiv\frac{\mathrm B_{1ij}(\lambda)+\mathrm B_{2ij}(\lambda)}{2},
    &\qquad
    \mathrm B_{a,ij}(\lambda)&\equiv\mathrm B_{1ij}(\lambda)-\mathrm B_{2ij}(\lambda),
    \label{eq:sk-magnetic-ra}
\end{align}
where the tidal components are expressed in the common spatial frame of Sec.~\ref{subsubsec:implementation}. As in Sec.~\ref{subsec:sk-formalism}, we omit the subscript $r$ on the averages.

All six quantities are invariant under the doubled spacetime diffeomorphisms. Under the common local spatial-frame rotations, $b$ and $b_a$ are scalars, and the average and difference tidal tensors transform as rank-two spatial tensors. Since the covariant worldline derivative $D_\lambda$ in Eq.~\eqref{co-dev_common} uses the same connection on both branches, it commutes with taking their averages and differences. For example,
$D_\lambda \mathrm E_{ij} = \frac{D_\lambda \mathrm E_{1ij} + D_\lambda \mathrm E_{2ij}}{2}$.
Also, $D_\lambda$ reduces to $\dd/\dd\lambda$ when acting on scalars $b$ and $b_a$.

These six quantities and their covariant worldline derivatives provide the building blocks for the state and quadrupolar tidal tensors. In Sec.~\ref{subsec:dissipative-eft}, we contract their spatial indices to form scalar operators and construct the SK worldline action through quadratic order in the difference fields.

\subsection{Schwinger--Keldysh worldline effective action}
\label{subsec:dissipative-eft}

We now use the covariant building blocks of Sec.~\ref{subsec:local-frame-in-SK} to construct the SK worldline effective action for the linear tidal response and Gaussian fluctuations of the quadrupole moments.

\paragraph{Power counting.}

First, we expand the SK worldline action in the difference fields and truncate at quadratic order, which corresponds to a Gaussian approximation for the noise. Second, we make a weak-field expansion, retaining terms through quadratic order in the tidal tensors $\mathrm E_{sij}$ and $\mathrm B_{sij}$. Finally, we assume that the tidal tensors and the internal state variable $b_s$ vary on timescales much longer than the internal relaxation time of the compact object. In the resulting derivative expansion, $b_s$, $\mathrm E_{sij}$, and $\mathrm B_{sij}$ count as zeroth order. We retain at most one derivative in terms linear in the difference fields and no derivatives in terms quadratic in them. As we show in Sec.~\ref{subsec:dynamicalKMS}, dynamical KMS symmetry relates the one-derivative response terms to the non-derivative noise terms.

\paragraph{General effective action.}

As in Sec.~\ref{subsec:gravitational-tidal-effects}, we restrict ourselves to parity-even interactions. For simplicity, we also omit operators that depend explicitly on the four-acceleration.\footnote{
As we show in App.~\ref{app:acceleration}, the symmetries imposed so far allow four such operators at this order. For thermal states, however, dynamical KMS symmetry requires their coefficients to vanish.
}
To make the response coefficients manifest, it is convenient to integrate by parts so that derivatives act only on the average fields. The general worldline effective action consistent with the symmetries
of Sec.~\ref{subsec:local-frame-in-SK} and the SK consistency conditions of Sec.~\ref{subsec:sk-formalism} then takes the form
\begin{align}
    S_{\mathrm{SK,wl}}
    =\int \dd\lambda\,\Bigl[
        -\left(
            \varepsilon\,b_a
            +b\mathcal Q_E^{ij}\,\mathrm E_{a,ij}
            +b\mathcal Q_B^{ij}\,\mathrm B_{a,ij}
        \right)
        +\frac{i}{2}\boldsymbol a^\top\mathbf{N}\boldsymbol a
    \Bigr],
    \label{eq:sk-worldline-effective-action}
\end{align}
where we have collected the difference fields into a column vector,
\begin{align}
    \boldsymbol a\equiv
    \begin{pmatrix}
        b_a\\ \mathrm E_a\\ \mathrm B_a
    \end{pmatrix}.
    \label{eq:sk-worldline-a-vector}
\end{align}
Here we suppress the spatial indices of the tidal tensors and use the inner product $A^\top B\equiv A^{ij}B_{ij}$ for symmetric traceless spatial tensors. The terms linear in the difference fields encode the deterministic response, while the quadratic term characterizes Gaussian noise. We now specify the response coefficients and the noise covariance matrix $\mathbf{N}$ in turn.

\paragraph{Response coefficients.}

At fixed tidal fields, the coefficient of $-b_a$ in Eq.~\eqref{eq:sk-worldline-effective-action} gives the comoving energy $\varepsilon$. Following Sec.~\ref{subsec:thermodynamic-interpretation}, we interpret $\varepsilon$ as the internal energy of the object. Separating the non-derivative part $\varepsilon_0$ from the first-derivative corrections, we write
\begin{align}
\varepsilon
&=\varepsilon_0(b,\mathrm E,\mathrm B)
+\gamma_b(b,\mathrm E,\mathrm B)\,b'
+\kappa_{bE}(b)\,\mathrm E^{ij}D_\lambda\mathrm E_{ij}
+\kappa_{bB}(b)\,\mathrm B^{ij}D_\lambda\mathrm B_{ij},
\label{eq:sk-comoving-energy-sym}
\end{align}
where the non-derivative part $\varepsilon_0$ has the same structure as the conservative comoving energy in Eq.~\eqref{eq:tidal-dressed-energy}:
\begin{align}
\varepsilon_0(b,\mathrm E,\mathrm B)
&\equiv m(b)
-\frac{1}{2}\varepsilon_E(b)\,\mathrm E_{ij}\mathrm E^{ij}
-\frac{1}{2}\varepsilon_B(b)\,\mathrm B_{ij}\mathrm B^{ij}.
\label{eq:sk-comoving-energy}
\end{align}
At the order of interest, $\gamma_b$ is also a linear combination of $1$, $\mathrm E_{ij}\mathrm E^{ij}$, and $\mathrm B_{ij}\mathrm B^{ij}$, with coefficients depending only on $b$.

Similarly, the electric and magnetic quadrupole moments take the form
\begin{align}
    \mathcal Q_E^{ij}
    &=-c_E(b)\,\mathrm E^{ij}
      +\frac{\gamma_E(b)}{b}D_\lambda\mathrm E^{ij}+\frac{\kappa_{Eb}(b)}{b}b'\mathrm E^{ij},
    \label{eq:sk-dissipative-electric-response}
    \\
    \mathcal Q_B^{ij}
    &=-c_B(b)\,\mathrm B^{ij}
      +\frac{\gamma_B(b)}{b}D_\lambda\mathrm B^{ij}+\frac{\kappa_{Bb}(b)}{b}b'\mathrm B^{ij}.
    \label{eq:sk-dissipative-magnetic-response}
\end{align}
Here $c_E$ and $c_B$ characterize the static quadrupole response, as in Eq.~\eqref{eq:induced-tidal-moments}, while the remaining terms describe first-derivative corrections. We emphasize that $\varepsilon_{E,B}$ and $c_{E,B}$ are a priori independent, since the mixing term $S_{\rm mix}$ in Eq.~\eqref{S_SK_schematic} can also contribute to the non-derivative response. For thermal states, however, we show in Sec.~\ref{subsec:dynamicalKMS} that dynamical KMS symmetry requires $\varepsilon_E=c_E+bc_{E,b}$ and $\varepsilon_B=c_B+bc_{B,b}$, in agreement with Eq.~\eqref{eq:tidal-dressed-energy}.

\paragraph{Gaussian noise.}

We now turn to the noise covariance matrix $\mathbf{N}$ in Eq.~\eqref{eq:sk-worldline-effective-action}. At the order of interest, isotropy and parity invariance restrict $\mathbf{N}$ to the form
\begin{align}
\mathbf{N}
=
\begin{pmatrix}
N_b & N_{Eb}^{\top} & N_{Bb}^{\top}\\
N_{Eb} & N_E\mathbf{1} & 0\\
N_{Bb} & 0 & N_B\mathbf{1}
\end{pmatrix}
\succeq 0,
\label{eq:sk-noise-matrix}
\end{align}
where $\mathbf{1}$ denotes the identity on the space of symmetric traceless spatial tensors and the inequality follows from the SK positivity condition~\eqref{eq:sk-positivity}. In components, we have
\begin{align}
\boldsymbol a^\top\mathbf{N}\boldsymbol a=N_b\, b_a^2
+N_E\,\mathrm E_{a,ij}\mathrm E_a^{ij}
+N_B\,\mathrm B_{a,ij}\mathrm B_a^{ij}
+2N_{Eb}^{ij}\,\mathrm E_{a,ij}b_a
+2N_{Bb}^{ij}\,\mathrm B_{a,ij}b_a.
\end{align}
The diagonal coefficients $N_b$, $N_E$, and $N_B$ characterize the noise strengths in the scalar, electric quadrupole, and magnetic quadrupole sectors, respectively. $N_E$ and $N_B$ depend only on $b$, while $N_b$ admits the same tidal dependence as $\varepsilon_0$ and $\gamma_b$. The off-diagonal entries $N_{Eb}$ and $N_{Bb}$ describe correlations between the scalar noise and the corresponding quadrupole noise. Their components $N_{Eb}^{ij}$ and $N_{Bb}^{ij}$ are proportional to $\mathrm E^{ij}$ and $\mathrm B^{ij}$, respectively, with proportionality factors depending only on $b$. Positive semidefiniteness of $\mathbf{N}$ requires $N_b,N_E,N_B\geq 0$ and also constrains the mixed noise coefficients.

At this stage, the noise coefficients are independent of the response coefficients. In Sec.~\ref{subsec:dynamicalKMS}, we derive the fluctuation--dissipation relations for thermal states by imposing dynamical KMS symmetry.

\subsection{Deterministic equation of motion}
\label{subsec:DEoM}

We now derive the deterministic worldline equation governing both the motion of the compact object and the evolution of its internal state.
For this purpose, we introduce the $r$-$a$ basis for the worldline embeddings and the spacetime metrics.
We take the averages and differences at equal $\lambda$ for the worldline embeddings $X^\mu_{1,2}(\lambda)$ and at the same coordinate values $x^\mu$ for the spacetime metrics $g_{1,2\mu\nu}(x)$,
\begin{align}
    X^\mu(\lambda)
    &\equiv\frac{X_1^\mu(\lambda)+X_2^\mu(\lambda)}{2},
    &\qquad
    X_a^\mu(\lambda)
    &\equiv X_1^\mu(\lambda)-X_2^\mu(\lambda),
    \label{X_r-a}\\
    g_{\mu\nu}(x)
    &\equiv\frac{g_{1\mu\nu}(x)+g_{2\mu\nu}(x)}{2},
    &\qquad
    g_{a\mu\nu}(x)
    &\equiv g_{1\mu\nu}(x)-g_{2\mu\nu}(x).
    \label{g_r-a}
\end{align}
We use the average metric $g_{\mu\nu}$ and its inverse to raise and lower spacetime indices.
For a spacetime vector $V^\mu(\lambda)$ along the average worldline $X^\mu(\lambda)$, the covariant worldline derivative is given by
\begin{align}
    D_\lambda V^\mu
    =V^{\prime\mu}
    +\Gamma^\mu_{\rho\sigma}[g](X)X^{\prime\rho}V^\sigma,
    \label{eq:Dlambda-four}
\end{align}
where $\Gamma^\mu_{\rho\sigma}[g]$ are the Christoffel symbols of the average metric.
On spatial-frame indices, $D_\lambda$ acts through the common $SO(3)$ connection as in Eq.~\eqref{co-dev_common}.
This connection is induced on each branch by the corresponding spacetime Levi-Civita connection, as in Eq.~\eqref{eq:in-out-tidal-frame-derivative}.

\paragraph{Equations of motion from the worldline SK action.}

As discussed in Sec.~\ref{subsec:sk-formalism}, the deterministic equations of motion~\eqref{eq:sk-deterministic-eom} follow from the terms linear in the difference fields.
In the worldline SK action~\eqref{eq:sk-worldline-effective-action}, $X_a^\mu$ enters at this order through $b_a$, $\mathrm E_{a,ij}$, and $\mathrm B_{a,ij}$.
For the variation with respect to $X_a^\mu$, it thus suffices to expand these quantities to first order in $X_a^\mu$ at $g_{a\mu\nu}=0$.\footnote{
To see explicitly how the metric difference ensures invariance under the doubled spacetime diffeomorphisms~\eqref{doubled-diffs_g}--\eqref{doubled-diffs_X}, let us consider the expansion of $b_a$ for nonzero $g_{a\mu\nu}$,
\begin{align}
    b_a=-u_\mu D_\lambda X_a^\mu
    -\frac{b}{2}g_{a\mu\nu}(X)u^\mu u^\nu
    +O(a^3).
\end{align}
Consider infinitesimal diffeomorphisms acting with opposite signs on the two branches, $\xi_{1,2}^\mu(x)=\pm\frac{1}{2}\xi_a^\mu(x)$, where we count $\xi_a^\mu$ as first order in the difference fields (see also~\cite{Glorioso:2017fpd,Lau:2024mqm}).
Under these transformations, we have
\begin{alignat}{2}
    \delta X^\mu&=O(a^2),
    &\qquad
    \delta X_a^\mu&=-\xi_a^\mu(X)+O(a^3),
    \nonumber\\
    \delta g_{\mu\nu}&=O(a^2),
    &\qquad
    \delta g_{a\mu\nu}&=\nabla_\mu\xi_{a\nu}+\nabla_\nu\xi_{a\mu}.
\end{alignat}
The variations of the two terms in $b_a$ therefore cancel at first order in the difference fields.
An analogous cancellation occurs for $\mathrm E_{a,ij}$ and $\mathrm B_{a,ij}$ when the metric difference is retained.
}
Expanding the induced einbeins in Eq.~\eqref{doubled-vierbein} and taking their difference, we obtain
\begin{align}
    b_a=-u_\mu D_\lambda X_a^\mu+O(a^3),
    \label{eq:sk-einbein-covariant-difference}
\end{align}
where even powers of the difference fields cancel under the interchange of the two branches.
Here $u^\mu$ is the unit tangent to the average worldline with respect to the average metric $g_{\mu\nu}$.
At vanishing difference fields, we have $u^\mu=X^{\prime\mu}/b$.
As shown in App.~\ref{app:relative-rotation}, $u^\mu$ differs from the average of the two branch four-velocities after parallel transport to $X(\lambda)$ only at $O(a^2)$, which does not affect the linear term in $b_a$.

We now substitute Eq.~\eqref{eq:sk-einbein-covariant-difference} and the corresponding expansions of the tidal components derived in App.~\ref{app:relative-rotation} into the worldline SK action~\eqref{eq:sk-worldline-effective-action}, which we write as $S_{\mathrm{SK,wl}}=\int\dd\lambda\,L_{\mathrm{SK,wl}}$.
Among the terms linear in $X_a^\mu$, only the following contribute to the perturbative equation of motion through quadratic order in the tidal fields (see App.~\ref{app:frame-rotation-order} for details
of the power counting),
\begin{align}
    L_{\mathrm{SK,wl}}
    &\supset p_\mu D_\lambda X_a^\mu
    -bX_a^\mu u^\alpha u^\beta
    \left(
        \mathcal Q_E^{\rho\sigma}
        \nabla_\mu C_{\rho\alpha\sigma\beta}
        +\mathcal Q_B^{\rho\sigma}
        \nabla_\mu{}^\star C_{\rho\alpha\sigma\beta}
    \right).
    \label{eq:sk-action-expanded}
\end{align}
In the first term, the coefficient $p_\mu$ of $D_\lambda X_a^\mu$ is the worldline momentum.
Its component along $u^\mu$ comes from the einbein term $-\varepsilon b_a$, while the transverse component arises from the dependence of the tidal components on the four-velocity.
As in the conservative theory of Sec.~\ref{subsec:gravitational-tidal-effects}, we can thus decompose the momentum as
\begin{align}
    p_\mu
    &\equiv\left.
        \frac{\partial L_{\mathrm{SK,wl}}}
        {\partial X_a^{\prime\mu}}
    \right|_{\Phi_a=0}
    =\varepsilon u_\mu+p_{\perp\mu},
    \label{eq:sk-worldline-momentum-definition}\\
    p_{\perp\mu}
    &=-2\Delta_\mu{}^\alpha
    \left(
        \mathcal Q_E^{\rho\sigma}C_{\rho\alpha\sigma\beta}
        +\mathcal Q_B^{\rho\sigma}{}^\star C_{\rho\alpha\sigma\beta}
    \right)u^\beta,
    \label{eq:sk-effective-worldline-momentum}
\end{align}
where $\Delta_\mu{}^\alpha=\delta_\mu{}^\alpha+u_\mu u^\alpha$ projects onto the local rest space.
Here we have expressed the quadrupole moments in spacetime components as $\mathcal Q_{E,B}^{\rho\sigma}\equiv e_i^\rho e_j^\sigma\mathcal Q_{E,B}^{ij}$, using the orthonormal spatial frame $e_i^\mu$ defined along the average worldline in App.~\ref{app:relative-rotation}.
Integrating the first term in Eq.~\eqref{eq:sk-action-expanded} by parts and setting the coefficient of $X_a^\mu$ to zero, we obtain the deterministic worldline equation of motion,
\begin{align}
    D_\tau p_\mu
    &=-\mathcal Q_E^{\rho\sigma}u^\alpha u^\beta
        \nabla_\mu C_{\rho\alpha\sigma\beta}
      -\mathcal Q_B^{\rho\sigma}u^\alpha u^\beta
        \nabla_\mu{}^\star C_{\rho\alpha\sigma\beta},
    \label{eq:sk-worldline-equation-of-motion}
\end{align}
where we have used $\dd\tau=b\,\dd\lambda$ and $D_\tau=b^{-1}D_\lambda$.

We can also use Eq.~\eqref{eq:sk-worldline-equation-of-motion} to determine how the tidal interactions affect the internal energy of the compact object.
Differentiating the comoving energy $\varepsilon=-u^\mu p_\mu$ with respect to proper time and using $u_\mu D_\tau u^\mu=0$, we obtain
\begin{align}
    \dot\varepsilon
    &=-u^\mu D_\tau p_\mu-p_{\perp\mu}D_\tau u^\mu
    =\mathcal Q_E^{ij}D_\tau\mathrm E_{ij}
      +\mathcal Q_B^{ij}D_\tau\mathrm B_{ij}.
    \label{eq:sk-comoving-energy-evolution}
\end{align}
In the last equality, the contribution from $p_{\perp\mu}$ in Eq.~\eqref{eq:sk-effective-worldline-momentum} accounts for the derivatives acting on the two factors of $u^\mu$ in each tidal tensor.
Eq.~\eqref{eq:sk-comoving-energy-evolution} generalizes the conservative result~\eqref{eq:tidal-dressed-energy-evolution} to include the dissipative quadrupole response.

\paragraph{Illustration of dissipative dynamics.}

We now illustrate how the dissipative quadrupole response gives rise to both tidal friction and an increase in the internal energy of the compact object.
Consider a compact object of intrinsic mass $m(b)$ moving radially in the gravitational field of a much heavier, spherically symmetric body of mass $M$.
We work in the regime $m(b)/M\ll1$, $G_NM/r\ll1$, and $|\dot r|\ll1$, where $r$ is the radial separation and $\dot r=\dd r/\dd\tau$.
For purely radial motion, the magnetic tidal tensor vanishes, $\mathrm B_{ij}=0$.
In this purely electric configuration, the transverse momentum correction in Eq.~\eqref{eq:sk-effective-worldline-momentum} vanishes, giving $p_\mu=\varepsilon u_\mu$.
In the spatial frame $(e_1,e_2,e_3)=(e_{\hat r},e_{\hat\theta},e_{\hat\phi})$, the electric tidal components take the form
\begin{align}
    \mathrm E_{ij}(r)\simeq
    \frac{G_NM}{r^3}\operatorname{diag}(-2,1,1).
\end{align}

To isolate the dissipative quadrupole response, we set $c_E=c_B=0$, as for a four-dimensional Schwarzschild black hole~\cite{Binnington:2009bb}.
As in Sec.~\ref{subsec:dissipative-eft}, we consider weak, slowly varying tidal fields and retain terms through quadratic order in the tidal tensors.
We further assume that $b$ varies only in response to the tidal field, so that $b'$ starts at quadratic order in the tidal field.\footnote{
Since $\mathrm E_{ij}$ is traceless, isotropy rules out any contribution to $b$ linear in $\mathrm E_{ij}$ or its proper-time derivatives.
Denoting the constant value of $b$ in the absence of tides by $b_0$, we therefore have
$b=b_0+O(\mathrm E^2)$ and $b'=O(\mathrm E^2)$.
}
The term proportional to $b'\mathrm E^{ij}$ in Eq.~\eqref{eq:sk-dissipative-electric-response} is therefore beyond the order considered here.
The electric quadrupole moment then takes the form
\begin{align}
    \mathcal Q_E^{ij}
    =\gamma_E(b)D_\tau\mathrm E^{ij}
    \simeq\gamma_E(b)\dot r\,\partial_r\mathrm E^{ij}.
\end{align}
Substituting this response into Eqs.~\eqref{eq:sk-worldline-equation-of-motion} and~\eqref{eq:sk-comoving-energy-evolution}, we obtain, at leading nonrelativistic order,
\begin{align}
    \varepsilon\left(\ddot r+\frac{G_NM}{r^2}\right)
    &\simeq-\mathcal Q_E^{ij}\partial_r\mathrm E_{ij}
    \simeq-\frac{54\gamma_E(b)(G_NM)^2}{r^8}\dot r,
    \label{eq:sk-radial-tidal-friction}\\
    \dot\varepsilon
    &\simeq\dot r\,\mathcal Q_E^{ij}\partial_r\mathrm E_{ij}
    \simeq\frac{54\gamma_E(b)(G_NM)^2}{r^8}\dot r^2.
    \label{eq:sk-radial-tidal-heating}
\end{align}
For $\gamma_E>0$, the tidal force opposes the radial motion and produces a perturbative correction to the Newtonian trajectory.
Comparing the two equations, we see that the work done against tidal friction increases the internal energy of the compact object.
For thermal states, this increase can be interpreted as tidal heating, as we show in Sec.~\ref{subsec:entropy-production}.

\section{Entropy production and tidal heating of a black hole}
\label{sec:dynamicalKMS}

The thermodynamic interpretation of the conservative worldline EFT in Sec.~\ref{subsec:thermodynamic-interpretation} does not follow from rigid translations of the internal clock alone.
Following Refs.~\cite{Crossley:2015evo,Glorioso:2017fpd,Liu:2018kfw}, we give this interpretation a statistical basis by imposing dynamical KMS symmetry on the SK action of Sec.~\ref{sec:SKEFT}.
In Sec.~\ref{subsec:dynamicalKMS}, we relate the equilibrium internal energy to the static tidal response and derive the fluctuation--dissipation and Onsager relations.
In Sec.~\ref{subsec:entropy-production}, we construct the worldline entropy, which is proportional to the Noether charge of Sec.~\ref{subsec:thermodynamic-interpretation} in the conservative limit and has a nonnegative production rate in the presence of dissipation.
Finally, in Sec.~\ref{sec:schwarzschild-example}, we match the EFT to the thermodynamics and tidal response of a Schwarzschild black hole.

\subsection{Dynamical KMS invariance of the worldline action}
\label{subsec:dynamicalKMS}

The KMS condition relates equilibrium correlation functions with different operator orderings through an imaginary-time shift. We first express this shift in terms of the internal clock $\lambda$.

\paragraph{Dynamical KMS transformation on the worldline.}
As in Sec.~\ref{subsec:thermodynamic-interpretation}, the einbein $b$ relates the inverse-temperature scale $\beta_0$ of the internal clock to the local temperature,
\begin{align}
    \beta(\lambda)=\beta_0b(\lambda),\qquad
    T(\lambda)=\frac{1}{\beta_0b(\lambda)}
    .
    \label{eq:sk-thermal-worldline-flow}
\end{align}
Since $\dd\tau=b\,\dd\lambda$, the imaginary proper-time shift by $i\beta(\lambda)$ corresponds locally to $\lambda\to\lambda+i\beta_0$. 
We assume that the internal degrees of freedom integrated out in Sec.~\ref{subsec:sk-formalism} remain in local thermal equilibrium at $T(\lambda)$. We encode this assumption by imposing dynamical KMS symmetry on the worldline SK action. The dynamical KMS transformation combines a relative shift of the two SK branches in imaginary clock time with a time-reversing antiunitary symmetry $\Theta$ of the microscopic theory, such as $\mathsf{T}$, $\mathsf{PT}$, or $\mathsf{CPT}$.

For the low frequencies of interest, we take the classical statistical limit. Restoring $\hbar$, we write $\Phi_{1,2}=\Phi\pm\hbar\widehat{\Phi}_a/2$ and take $\hbar\to0$ at fixed $\Phi$, $\widehat{\Phi}_a$, and $\beta_0$.\footnote{In the Gaussian approximation of Sec.~\ref{subsec:dissipative-eft}, we retain terms through quadratic order in the difference fields. In terms of the rescaled fields, the noise strengths $N_{E,B}=2\gamma_{E,B}/\beta_0$ in Eq.~\eqref{eq:worldline-local-fdt} remain finite. The quadratic noise terms thus contribute to $S_{\rm SK}/\hbar$ at the same order in $\hbar$ as the linear dissipative terms.}
The branch difference and the relative clock shift $i\hbar\beta_0$ are both $O(\hbar)$. Expanding the two worldline embeddings to first order gives the finite thermal shift $i\beta_0 X^{\prime\mu}=i\beta u^\mu$ of $\widehat X_a^\mu$.
We henceforth suppress the hats and denote the transformed fields by tildes. Combining the thermal shift with $\Theta$, we obtain
\begin{align}
    \widetilde X^\mu(\lambda)
    &= (\Theta X)^\mu(-\lambda),
    &
    \widetilde X_a^\mu(\lambda)
    &= (\Theta X_a)^\mu(-\lambda)
       + i\beta_0(\Theta X')^\mu(-\lambda).
    \label{eq:kms-retained-field-transformation}
\end{align}
Here $-\lambda$ reverses the worldline clock, while $\Theta$ acts on the spacetime components. The prime denotes differentiation before time reversal, so that $X^{\prime\mu}(-\lambda)=\left.\frac{\dd X^\mu(s)}{\dd s}\right|_{s=-\lambda}$.
The thermal shift of $X_a^\mu$ in Eq.~\eqref{eq:kms-retained-field-transformation} induces corresponding shifts in $b_a$, $\mathrm E_{a,ij}$, and $\mathrm B_{a,ij}$, as derived in Eqs.~\eqref{eq:sk-longitudinal-einbein-variation} and~\eqref{eq:sk-longitudinal-variation} of App.~\ref{app:relative-rotation} with $\alpha=i\beta_0$. For $\Theta=\mathsf{T}$, the full dynamical KMS transformation in the common spatial frame then takes the form
\begin{align}
    \widetilde b(\lambda)
    &=b(-\lambda),
    &
    \widetilde b_a(\lambda)
    &=b_a(-\lambda)+i\beta_0 b'(-\lambda),
    \nonumber\\
    \widetilde{\mathrm E}_{ij}(\lambda)
    &=\mathrm E_{ij}(-\lambda),
    &
    \widetilde{\mathrm E}_{a,ij}(\lambda)
    &=\mathrm E_{a,ij}(-\lambda)
      +i\beta_0(D_\lambda\mathrm E_{ij})(-\lambda),
    \nonumber\\
    \widetilde{\mathrm B}_{ij}(\lambda)
    &=-\mathrm B_{ij}(-\lambda),
    &
    \widetilde{\mathrm B}_{a,ij}(\lambda)
    &=-\mathrm B_{a,ij}(-\lambda)
      -i\beta_0(D_\lambda\mathrm B_{ij})(-\lambda).
    \label{eq:kms-trsf}
\end{align}
The thermal shift of $b_a$ follows from Eq.~\eqref{eq:sk-einbein-covariant-difference} using $g_{\mu\nu}X^{\prime\mu}D_\lambda X^{\prime\nu}=-bb'$. The tidal tensors have opposite time-reversal parities because the local-frame Weyl components entering $\mathrm E_{ij}$ have two temporal indices and those entering $\mathrm B_{ij}$ have one.

\paragraph{Dynamical KMS invariance and thermodynamic identities.}
We first examine how invariance under Eq.~\eqref{eq:kms-trsf} relates $\varepsilon_E$ and $\varepsilon_B$ in Eq.~\eqref{eq:sk-comoving-energy} to the static response coefficients $c_E$ and $c_B$. To this end, we decompose the action in Eqs.~\eqref{eq:sk-worldline-effective-action}--\eqref{eq:sk-dissipative-magnetic-response} as
\begin{align}
    S_{\mathrm{SK,wl}}
    =\int \dd\lambda\,L_{\mathrm{SK,wl}},
    \qquad
    L_{\mathrm{SK,wl}}
    =L_{\mathrm{cons}}+L_{\mathrm{diss}}+L_{\mathrm{noise}},
    \label{eq:sk-worldline-lagrangian-decomposition}
\end{align}
where
\begin{align}
    L_{\mathrm{cons}}
    &=-\varepsilon_0(b,\mathrm E,\mathrm B)b_a
      +b c_E(b)\,\mathrm E^{ij}\mathrm E_{a,ij}
      +b c_B(b)\,\mathrm B^{ij}\mathrm B_{a,ij},
    \nonumber\\
    L_{\mathrm{diss}}
    &=-\boldsymbol a^\top\mathbf{\Gamma} D_\lambda\boldsymbol r,
    \qquad
    L_{\mathrm{noise}}
    =\frac{i}{2}\boldsymbol a^\top\mathbf{N}\boldsymbol a.
    \label{eq:sk-worldline-lagrangian-components}
\end{align}
Here $L_{\mathrm{cons}}$ contains the terms linear in the difference fields with no worldline derivatives of $b$, $\mathrm E_{ij}$, or $\mathrm B_{ij}$. The vector $\boldsymbol a$ and the matrix $\mathbf{N}$ are defined in Eqs.~\eqref{eq:sk-worldline-a-vector} and~\eqref{eq:sk-noise-matrix}, respectively. In the same basis, we define the column vector of average fields and the dissipative response matrix by
\begin{align}
    \boldsymbol r
    \equiv\begin{pmatrix}
        b\\ \mathrm E\\ \mathrm B
    \end{pmatrix},
    &\qquad
    \mathbf{\Gamma}
    \equiv\begin{pmatrix}
        \gamma_b & \kappa_{bE}\mathrm E^\top & \kappa_{bB}\mathrm B^\top\\
        \kappa_{Eb}\mathrm E & \gamma_E\mathbf 1 & 0\\
        \kappa_{Bb}\mathrm B & 0 & \gamma_B\mathbf 1
    \end{pmatrix}.
    \label{eq:sk-dissipative-response-matrix}
\end{align}
The covariant derivative $D_\lambda$ acts on each component of $\boldsymbol r$, with $D_\lambda b=b'$. At this stage, we do not assume that $\mathbf{\Gamma}$ is symmetric.

We denote the change under the dynamical KMS transformation by $\delta_{\mathrm{KMS}}$. Relabeling $-\lambda$ as $\lambda$ in the transformed action, we define this change for each term $L$ in the worldline Lagrangian by
\begin{align}
    (\delta_{\mathrm{KMS}}L)(\lambda)
    \equiv
    \left.L[\widetilde{\Phi},\widetilde{\Phi}_a](s)\right|_{s=-\lambda}
    -L[\Phi,\Phi_a](\lambda).
    \label{eq:delta_KMS}
\end{align}
In the first term, worldline derivatives act on the transformed fields before we set $s=-\lambda$.
Each term in $L_{\mathrm{cons}}$ is even under time reversal, so only the thermal shifts in Eq.~\eqref{eq:kms-trsf} contribute to its KMS variation. They give
\begin{align}
    \delta_{\mathrm{KMS}}L_{\mathrm{cons}}
    =-i\beta_0\left[
        \varepsilon_0 b'
        -bc_E\mathrm E^{ij}D_\lambda\mathrm E_{ij}
        -bc_B\mathrm B^{ij}D_\lambda\mathrm B_{ij}
    \right].
\end{align}
At vanishing difference fields, the KMS variations of $L_{\mathrm{diss}}$ and $L_{\mathrm{noise}}$ start at second order in worldline derivatives. Dynamical KMS invariance therefore requires the one-derivative contribution above to be a total derivative off shell. Since this condition must hold for arbitrary histories, the coefficients of $b'$, $D_\lambda\mathrm E_{ij}$, and $D_\lambda\mathrm B_{ij}$ inside the brackets must be the partial derivatives of a single local function. Writing this function as $bF_{\mathrm{wl}}$, we obtain the integrability condition
\begin{align}
    \dd(bF_{\mathrm{wl}})
    &=\varepsilon_0\,\dd b
      -\frac{bc_E}{2}\,\dd(\mathrm E_{ij}\mathrm E^{ij})
      -\frac{bc_B}{2}\,\dd(\mathrm B_{ij}\mathrm B^{ij}).
    \label{eq:sk-worldline-integrability}
\end{align}
Evaluating it along the worldline gives
\begin{align}
    \delta_{\mathrm{KMS}}L_{\mathrm{cons}}
    &=-i\beta_0\frac{\dd}{\dd\lambda}(bF_{\mathrm{wl}}).
    \label{eq:kms-conservative-variation}
\end{align}
Integrating the tidal terms in Eq.~\eqref{eq:sk-worldline-integrability} at fixed $b$ determines $F_{\mathrm{wl}}(b,\mathrm E_{ij},\mathrm B_{ij})$ up to its value in the absence of tides, $f(b)\equiv F_{\mathrm{wl}}(b,0,0)$. The coefficient of $\dd b$ then determines the non-derivative part $\varepsilon_0$ of the comoving energy. We thus obtain
\begin{align}
    F_{\mathrm{wl}}(b,\mathrm E,\mathrm B)
    &=f(b)-\frac12 c_E(b)\mathrm E_{ij}\mathrm E^{ij}
          -\frac12 c_B(b)\mathrm B_{ij}\mathrm B^{ij},
    \label{eq:sk-worldline-free-energy}\\
    \varepsilon_0
    &=F_{\mathrm{wl}}+b\left(\frac{\partial F_{\mathrm{wl}}}{\partial b}\right)_{\mathrm E_{ij},\mathrm B_{ij}}.
    \label{eq:sk-energy-free-energy-relation}
\end{align}
Comparing the resulting expression for $\varepsilon_0$ with Eq.~\eqref{eq:sk-comoving-energy}, we find
\begin{align}
    m=f+bf_{,b},
    \qquad
    \varepsilon_E=c_E+bc_{E,b},
    \qquad
    \varepsilon_B=c_B+bc_{B,b}.
    \label{eq:sk-energy-response-relations}
\end{align}
Dynamical KMS symmetry thus fixes the tidal dependence of $\varepsilon_0$ in terms of the static response coefficients, reproducing the conservative result in Eq.~\eqref{eq:tidal-dressed-energy}. Since $T=(\beta_0 b)^{-1}$, Eq.~\eqref{eq:sk-energy-free-energy-relation} is the standard relation between the equilibrium internal energy and Helmholtz free energy at fixed tidal fields. The equilibrium free energy $F_{\mathrm{wl}}$ therefore has the same form as $F_{\mathrm H}$ in Sec.~\ref{subsec:thermodynamic-interpretation}, with $f$, $c_E$, and $c_B$ determined by matching.

\paragraph{Fluctuation--dissipation and Onsager relations.}
We next consider the dissipative and noise terms in Eq.~\eqref{eq:sk-worldline-lagrangian-components}. As discussed in Sec.~\ref{subsec:dissipative-eft}, $N_{Eb}^{ij}$ and $N_{Bb}^{ij}$ are proportional to $\mathrm E^{ij}$ and $\mathrm B^{ij}$, respectively. The mixed electric entries of both $\mathbf{\Gamma}$ and $\mathbf{N}$ are therefore even under time reversal, while the mixed magnetic entries are odd. Applying the dynamical KMS transformation in Eq.~\eqref{eq:kms-trsf}, we obtain
\begin{align}
    \delta_{\mathrm{KMS}}(L_{\mathrm{diss}}+L_{\mathrm{noise}})
    =\left(\boldsymbol a+\frac{i\beta_0}{2}D_\lambda\boldsymbol r\right)^\top
    \left(2\mathbf{\Gamma}-\beta_0\mathbf{N}\right)
    D_\lambda\boldsymbol r.
    \label{eq:kms-electric-variation}
\end{align}
Dynamical KMS invariance requires this change to be a total derivative off shell. By varying the metric difference $g_{a\mu\nu}$ and its spacetime derivatives on the worldline, we can vary the components of $\boldsymbol a$ independently. Since $\boldsymbol a$ enters Eq.~\eqref{eq:kms-electric-variation} without derivatives, its coefficient must vanish for arbitrary $D_\lambda\boldsymbol r$. We thus obtain the local fluctuation--dissipation relation
\begin{align}
    \mathbf{\Gamma}=\frac{\beta_0}{2}\mathbf{N}.
    \label{eq:worldline-local-fdt}
\end{align}
With this relation, the change in Eq.~\eqref{eq:kms-electric-variation} vanishes identically. The diagonal entries give $\beta_0 N_b=2\gamma_b$, $\beta_0 N_E=2\gamma_E$, and $\beta_0 N_B=2\gamma_B$. Since the noise covariance matrix $\mathbf{N}$ is symmetric, the dissipative response matrix $\mathbf{\Gamma}$ must also be symmetric. Its off-diagonal entries therefore satisfy the Onsager reciprocity relations
\begin{align}
    \kappa_{bE}=\kappa_{Eb},
    \qquad
    \kappa_{bB}=\kappa_{Bb}.
    \label{eq:worldline-onsager-relations}
\end{align}
Furthermore, SK positivity in Eq.~\eqref{eq:sk-noise-matrix} implies that $\mathbf{\Gamma}$ is positive semidefinite. In particular, $\gamma_b,\gamma_E,\gamma_B\geq0$, while the mixed coefficients can have either sign.

\subsection{Worldline entropy from dynamical KMS symmetry}
\label{subsec:entropy-production}

Following the Noether-like construction of the entropy current in Refs.~\cite{Glorioso:2017fpd,Liu:2018kfw}, we use dynamical KMS symmetry to identify the worldline entropy. This procedure parallels the derivation of the Noether charge for rigid worldline translations in Secs.~\ref{subsec:reparam-to-translation} and \ref{subsec:thermodynamic-interpretation}.

\paragraph{Entropy as a Noether-like charge.}
As shown in Sec.~\ref{subsec:dynamicalKMS}, the full dynamical KMS transformation changes the worldline SK Lagrangian by the total derivative of a local function $K_{\rm KMS}$,
\begin{align}
    \delta_{\mathrm{KMS}}L_{\mathrm{SK,wl}}
    &=\frac{\dd K_{\mathrm{KMS}}}{\dd\lambda}.
    \label{eq:kms-total-derivative}
\end{align}
By Eq.~\eqref{eq:worldline-local-fdt}, the KMS variations of $L_{\mathrm{diss}}$ and $L_{\mathrm{noise}}$ cancel in Eq.~\eqref{eq:kms-electric-variation}. The conservative part in Eq.~\eqref{eq:kms-conservative-variation} thus gives
\begin{align}
    K_{\mathrm{KMS}}\equiv-i\beta_0 bF_{\mathrm{wl}}.
    \label{eq:sk-thermal-boundary-term}
\end{align}
Recall that in the usual Noether construction, the conserved charge is the difference between the boundary term in the first variation and the one fixed by the symmetry. Having determined $K_{\mathrm{KMS}}$, we now consider the first variation of the SK action under the thermal shift $\delta X_a^\mu=i\beta_0 X^{\prime\mu}$ in Eq.~\eqref{eq:kms-retained-field-transformation}, holding the average fields and the metric difference fixed. The relabeling in Eq.~\eqref{eq:delta_KMS} lets us compare the resulting boundary term with $K_{\mathrm{KMS}}$ at the same value of $\lambda$. Evaluating this first variation at $\Phi_a=0$ gives
\begin{align}
    \left.\delta L_{\mathrm{SK,wl}}\right|_{\Phi_a=0}
    =\mathcal E_\mu\,\delta X_a^\mu
    +\frac{\dd}{\dd\lambda}\left(p_\mu\delta X_a^\mu\right),
    \label{eq:sk-worldline-noether-variation}
\end{align}
where $p_\mu$ is the worldline momentum defined in Eq.~\eqref{eq:sk-worldline-momentum-definition} and $\mathcal E_\mu$ is the Euler--Lagrange derivative
\begin{align}
    \mathcal E_\mu
    \equiv \left.\frac{\delta S_{\mathrm{SK,wl}}}{\delta X_a^\mu}\right|_{\Phi_a=0}.
    \label{eq:sk-noether-variation-definitions}
\end{align}
Here $\delta$ denotes the ordinary first variation and $\delta_{\mathrm{KMS}}$ denotes the change under the full dynamical KMS transformation. The boundary term in Eq.~\eqref{eq:sk-worldline-noether-variation} then becomes
\begin{align}
    K_{\mathrm{var}}\equiv i\beta_0p_\mu X^{\prime\mu}.
    \label{eq:sk-thermal-symplectic-term}
\end{align}
Following the Noether construction of Sec.~\ref{subsec:reparam-to-translation}, we define the worldline entropy from the difference of the two boundary terms,
\begin{align}
    \mathcal S_{\mathrm{KMS}}
    &\equiv i\left(K_{\mathrm{var}}-K_{\mathrm{KMS}}\right)
    \nonumber\\
    &=-\beta_0\left(p_\mu X^{\prime\mu}+bF_{\mathrm{wl}}\right)
    \nonumber\\
    &=\beta_0 b(\varepsilon-F_{\mathrm{wl}})
    \nonumber\\
    &=\beta_0b^2
    \left(\frac{\partial F_{\mathrm{wl}}}{\partial b}\right)_{\mathrm E_{ij},\mathrm B_{ij}}
      +\beta_0 b(\varepsilon-\varepsilon_0).
    \label{eq:kms-worldline-entropy}
\end{align}
By Eqs.~\eqref{eq:sk-worldline-momentum-definition}
and~\eqref{eq:sk-effective-worldline-momentum},
$u^\mu p_{\perp\mu}=0$ and hence
$p_\mu X^{\prime\mu}=-b\varepsilon$. In the last line, we used Eq.~\eqref{eq:sk-energy-free-energy-relation} to separate the equilibrium entropy from its first-derivative correction. In the conservative limit, $\varepsilon=\varepsilon_0$ and we recover the identification of entropy with $\beta_0 Q_{\mathrm{rt}}$ in Eq.~\eqref{eq:worldline-entropy}.

\paragraph{Entropy production.}
The usual Noether argument would imply conservation of $\mathcal S_{\mathrm{KMS}}$ if the thermal shift alone gave the same total derivative as the full dynamical KMS transformation. Under the full transformation, which includes $\Theta$, the variations of $L_{\mathrm{diss}}$ and $L_{\mathrm{noise}}$ cancel. In the first variation along the thermal shift at vanishing difference fields, the quadratic noise term drops out, leaving a contribution from $L_{\mathrm{diss}}$.

Using Eqs.~\eqref{eq:sk-longitudinal-einbein-variation} and~\eqref{eq:sk-longitudinal-variation}, we find that the thermal shift $\delta X_a^\mu=i\beta_0 X^{\prime\mu}$ used to define $K_{\mathrm{var}}$ induces the variation
\begin{align}
    \delta\boldsymbol a=i\beta_0 D_\lambda\boldsymbol r.
    \label{eq:sk-thermal-shift-vector}
\end{align}
The resulting variation of $L_{\mathrm{cons}}$ reproduces Eq.~\eqref{eq:kms-conservative-variation}. Including the dissipative contribution in Eq.~\eqref{eq:sk-worldline-lagrangian-components}, we obtain
\begin{align}
    \left.\delta L_{\mathrm{SK,wl}}\right|_{\Phi_a=0}
    &=i\beta_0\mathcal E_\mu X^{\prime\mu}
      +\frac{\dd K_{\mathrm{var}}}{\dd\lambda}
    \nonumber\\
    &=\frac{\dd K_{\mathrm{KMS}}}{\dd\lambda}
      -i\beta_0(D_\lambda\boldsymbol r)^\top
      \mathbf{\Gamma} D_\lambda\boldsymbol r.
    \label{eq:sk-thermal-variation-dissipative}
\end{align}
Combining the boundary terms as in Eq.~\eqref{eq:kms-worldline-entropy} gives the off-shell entropy balance
\begin{align}
    \frac{\dd\mathcal S_{\mathrm{KMS}}}{\dd\lambda}
    =\beta_0\mathcal E_\mu X^{\prime\mu}
      +\beta_0(D_\lambda\boldsymbol r)^\top
      \mathbf{\Gamma} D_\lambda\boldsymbol r.
    \label{eq:sk-off-shell-entropy-balance}
\end{align}
The component of the worldline equation of motion entering Eq.~\eqref{eq:sk-off-shell-entropy-balance}, $\mathcal E_\mu X^{\prime\mu}=0$, is precisely the energy balance derived in Eq.~\eqref{eq:sk-comoving-energy-evolution}. Using this equation and the fluctuation--dissipation relation in Eq.~\eqref{eq:worldline-local-fdt}, we obtain
\begin{align}
    \frac{\dd\mathcal S_{\mathrm{KMS}}}{\dd\lambda}
    =\frac{\beta_0^2}{2}
    (D_\lambda\boldsymbol r)^\top
    \mathbf{N} D_\lambda\boldsymbol r
    \geq0.
    \label{eq:worldline-entropy-production}
\end{align}
The inequality follows from the positive semidefiniteness of the noise covariance matrix in Eq.~\eqref{eq:sk-noise-matrix}.

To identify the individual contributions to the heating rate in the compact object's rest frame, we return to the component form of the dissipative response. Using $\dd\tau=b\,\dd\lambda$, $T=(\beta_0 b)^{-1}$, and the Onsager relations in Eq.~\eqref{eq:worldline-onsager-relations}, we obtain
\begin{align}
    T\frac{\dd\mathcal S_{\mathrm{KMS}}}{\dd\tau}
    &=\gamma_b\left(\frac{\dd b}{\dd\tau}\right)^2
        +\gamma_E(D_\tau\mathrm E_{ij})(D_\tau\mathrm E^{ij})
        +\gamma_B(D_\tau\mathrm B_{ij})(D_\tau\mathrm B^{ij})
    \nonumber\\
    &\quad+2\frac{\dd b}{\dd\tau}\left[
        \kappa_{bE}\mathrm E^{ij}D_\tau\mathrm E_{ij}
        +\kappa_{bB}\mathrm B^{ij}D_\tau\mathrm B_{ij}
    \right].
    \label{eq:worldline-irreversible-power}
\end{align}
The terms proportional to $\gamma_E$ and $\gamma_B$ describe tidal heating due to the delayed response of the electric and magnetic quadrupoles. The remaining terms account for dissipation due to changes in $b$ and their coupling to the tidal response. In the example of radial motion in Sec.~\ref{subsec:DEoM}, only the electric quadrupole term contributes at quadratic order in the tidal field, and the heating rate coincides with the rate of increase in the internal energy in Eq.~\eqref{eq:sk-radial-tidal-heating}.

It is worth emphasizing that the irreversible heating rate in Eq.~\eqref{eq:worldline-irreversible-power} does not by itself determine the temperature evolution of the compact object. As discussed in Sec.~\ref{subsec:thermodynamic-interpretation}, the temperature can also change reversibly through the state dependence of the static tidal couplings. The reversible contribution involves a single proper-time derivative of the tidal invariants, whereas the irreversible heating rate is quadratic in the proper-time derivatives of the worldline variables. Both effects can therefore be relevant to the thermal evolution of compact objects in slowly varying tidal environments.

\subsection{Application to a Schwarzschild black hole}
\label{sec:schwarzschild-example}

We now use the entropy balance in Eq.~\eqref{eq:worldline-irreversible-power} to derive the tidal mass-growth rate of a four-dimensional Schwarzschild black hole. Equilibrium matching determines how the entropy varies with the black hole mass. To compute the rate of entropy production under tidal perturbations, we also need the dissipative response coefficients, which we fix by matching to the gravitational-wave absorption cross section. We then compare the time-averaged mass-growth rate with the leading result of black-hole perturbation theory.

\paragraph{Matching to equilibrium thermodynamics.}

We first set the external tidal fields to zero and match the EFT at each mass in the family of Schwarzschild solutions. The worldline free energy in Eq.~\eqref{eq:sk-worldline-free-energy} then reduces to $f(b)$, which fixes the intrinsic mass $m(b)$ through Eq.~\eqref{eq:dynamical-mass}.

For a Schwarzschild black hole of mass $M_{\mathrm{BH}}$, the horizon radius, Hawking temperature, and Bekenstein--Hawking entropy are~\cite{Hawking:1974sw}
\begin{align}
    r_{\mathrm{S}}\equiv 2G_NM_{\mathrm{BH}},\qquad
    T_H\equiv \frac{1}{8\pi G_NM_{\mathrm{BH}}},\qquad
    \mathcal S_{\mathrm{BH}}\equiv \frac{A_H}{4G_N}
    =4\pi G_NM_{\mathrm{BH}}^2,
    \label{eq:schwarzschild-thermodynamics}
\end{align}
where $A_H\equiv 4\pi r_{\mathrm{S}}^2$. For each solution, the einbein takes a constant value $b=b_\star$. Matching the mass and temperature gives
\begin{align}
    m(b_\star)=M_{\mathrm{BH}},\qquad
    \beta_0b_\star=T_H^{-1}=8\pi G_NM_{\mathrm{BH}}.
\end{align}
Since these conditions hold for every $M_{\mathrm{BH}}$, they fix the function $m(b)$,
\begin{align}
    m(b)=\frac{\beta_0b}{8\pi G_N}.
    \label{eq:schwarzschild-mass-temperature-matching}
\end{align}
From Eq.~\eqref{eq:schwarzschild-thermodynamics}, the free energy is $M_{\mathrm{BH}}-T_H\mathcal S_{\mathrm{BH}}=M_{\mathrm{BH}}/2$. Matching $f(b_\star)$ to this value gives
\begin{align}
    f(b)=\frac{m(b)}{2}=\frac{\beta_0 b}{16\pi G_N},
    \label{eq:schwarzschild-free-energy-matching}
\end{align}
which satisfies $f+b f_{,b}=m$ as required by Eq.~\eqref{eq:sk-energy-response-relations}.
In the absence of tides, the first-derivative correction $\varepsilon-\varepsilon_0$ reduces to $\gamma_b b'$, which vanishes on each equilibrium solution. Substituting $f(b)$ into the expression for the worldline entropy in Eq.~\eqref{eq:kms-worldline-entropy} then gives
\begin{align}
    \left.\mathcal S_{\mathrm{KMS}}\right|_{b'=0,\,\mathrm E_{ij}=\mathrm B_{ij}=0}
    =\beta_0b^2f_{,b}
    =4\pi G_Nm(b)^2,
    \label{eq:schwarzschild-equilibrium-entropy}
\end{align}
which at $b=b_\star$ agrees with the Bekenstein--Hawking entropy $\mathcal S_{\mathrm{BH}}$ of the corresponding black hole.

\paragraph{Tidal response and thermal fluctuations.}

We now turn on weak, slowly varying tides with $r_{\mathrm{S}}^2|\mathrm E_{ij}|,\,r_{\mathrm{S}}^2|\mathrm B_{ij}|\ll1$ and $|\omega|r_{\mathrm{S}}\ll1$, where $\omega$ is the characteristic angular frequency of the tides in the black hole's rest frame. We apply the matching relations adiabatically, assuming that the mass changes by only a small fraction over a tidal timescale.

We assume that the unresolved quadrupolar degrees of freedom remain in local thermal equilibrium at the Hawking temperature set by the instantaneous intrinsic mass $m(b)$. We therefore impose dynamical KMS symmetry as in Sec.~\ref{subsec:dynamicalKMS}. In four-dimensional general relativity, the static electric and magnetic Love coefficients of a Schwarzschild black hole vanish~\cite{Binnington:2009bb},
\begin{align}
    c_E(b)=c_B(b)=0.
    \label{eq:schwarzschild-static-love}
\end{align}
It follows from Eqs.~\eqref{eq:sk-worldline-free-energy} and~\eqref{eq:sk-energy-response-relations} that $F_{\mathrm{wl}}=f$ and $\varepsilon_0=m$. The worldline entropy in Eq.~\eqref{eq:kms-worldline-entropy} therefore takes the form\begin{align}
    \mathcal S_{\mathrm{KMS}}
    =4\pi G_N m(b)^2+\beta_0 b\bigl(\varepsilon-m(b)\bigr).
    \label{eq:schwarzschild-kms-entropy}
\end{align}
The first term is the equilibrium entropy in Eq.~\eqref{eq:schwarzschild-equilibrium-entropy}, while the second term arises from the first-derivative correction to the comoving energy.

We consider the deterministic response to weak tides, starting from equilibrium with no independent perturbation of $b$. By the same isotropy argument as in Sec.~\ref{subsec:DEoM}, $b'$ starts at quadratic order in the tidal amplitude. The terms proportional to $\gamma_b$, $\kappa_{bE}$, and $\kappa_{bB}$ in Eq.~\eqref{eq:worldline-irreversible-power} are then at least fourth order, so only the two diagonal quadrupole terms contribute at quadratic order.

Although the static Love coefficients vanish, the horizon absorbs energy from time-dependent tides. To fix $\gamma_E$ and $\gamma_B$, we match the gravitational-wave absorption cross section $\sigma_{\mathrm{abs}}(\omega)$, defined as the ratio of the time-averaged absorbed power to the time-averaged incident energy flux. For a Schwarzschild black hole, the low-frequency result is~\cite{Goldberger:2005cd}
\begin{align}
    \sigma_{\mathrm{abs}}(\omega)
    =\frac{4\pi}{45}r_{\mathrm{S}}^6\omega^4
    +O(\abs{\omega}^5),
    \qquad |\omega|r_{\mathrm{S}}\ll1.
    \label{eq:schwarzschild-absorption-cross-section}
\end{align}
At leading order in frequency, isotropy and parity make the absorption cross section independent of polarization. We therefore choose a $+$-polarized plane wave of amplitude $h_0$ propagating along the $z$ axis. In transverse-traceless (TT) gauge, the nonzero components of the metric perturbation $h_{ij}^{\mathrm{TT}}$ and the electric tidal field on the worldline are
\begin{align}
    h_{xx}^{\mathrm{TT}}=-h_{yy}^{\mathrm{TT}}=h_0\cos(\omega\tau),
    \qquad
    \mathrm E_{xx}=-\mathrm E_{yy}=\frac{\omega^2 h_0}{2}\cos(\omega\tau).
    \label{eq:schwarzschild-incident-wave}
\end{align}
The magnetic components $\mathrm B_{xy}=\mathrm B_{yx}$ have the same amplitude as $\mathrm E_{xx}$.

At leading adiabatic order, the heating rate and the intrinsic mass-growth rate agree when averaged over one period of the tidal response, as we show below.
We therefore use Eq.~\eqref{eq:worldline-irreversible-power} to compute the time-averaged absorbed power and the gravitational-wave stress tensor to compute the incident energy flux. Denoting the average over one period in proper time by $\langle\cdot\rangle$, we find
\begin{align}\notag
    \langle P_{\mathrm{abs}}\rangle
    &=\gamma_E\langle D_\tau\mathrm E_{ij}\,D_\tau\mathrm E^{ij}\rangle
     +\gamma_B\langle D_\tau\mathrm B_{ij}\,D_\tau\mathrm B^{ij}\rangle+O(\abs{\omega}^7)
     \\&=\frac{1}{4}(\gamma_E+\gamma_B)h_0^2\omega^6+O(\abs{\omega}^7),\\
    \langle\mathcal F_{\mathrm{inc}}\rangle
    &=\frac{1}{32\pi G_N}
      \left\langle
        \frac{\dd h_{ij}^{\mathrm{TT}}}{\dd\tau}
        \frac{\dd h_{\mathrm{TT}}^{ij}}{\dd\tau}
      \right\rangle=\frac{h_0^2\omega^2}{32\pi G_N}.
\end{align}
Their ratio gives the EFT absorption cross section,
\begin{align}
    \sigma_{\mathrm{abs}}^{\mathrm{EFT}}(\omega)
    &=\frac{\langle P_{\mathrm{abs}}\rangle}{\langle\mathcal F_{\mathrm{inc}}\rangle}
     =8\pi G_N(\gamma_E+\gamma_B)\omega^4+O(\abs{\omega}^5).
\end{align}
Matching the absorption cross section to Eq.~\eqref{eq:schwarzschild-absorption-cross-section} fixes only the sum $\gamma_E+\gamma_B$. For a Schwarzschild black hole, the electric and magnetic absorption coefficients are equal at this order, $\gamma_E=\gamma_B$~\cite{Goldberger:2005cd,Goldberger:2020wbx}. Combining these two conditions, we obtain
\begin{align}
    \gamma_E(b)=\gamma_B(b)
    =\frac{16}{45}G_N^5m(b)^6=\frac{r_{\mathrm{S}}^6}{180G_N},
    \label{eq:schwarzschild-dissipative-matching}
\end{align}
where $r_{\mathrm{S}}=2G_Nm(b)$ follows from the Schwarzschild matching.

The fluctuation--dissipation relations in Eq.~\eqref{eq:worldline-local-fdt} now fix the noise strengths $N_E$ and $N_B$ in clock time. Since $\dd\lambda=\dd\tau/b$, the strengths per unit proper time are $N_E/b$ and $N_B/b$. Using $\beta_H\equiv T_H^{-1}=\beta_0 b$ and Eq.~\eqref{eq:schwarzschild-dissipative-matching}, we obtain
\begin{align}
    \frac{N_E(b)}{b}=\frac{N_B(b)}{b}
    =2T_H\gamma_E(b)
    =\frac{4}{45\pi}G_N^4m(b)^5.
    \label{eq:schwarzschild-proper-time-noise}
\end{align}
For the electric quadrupole, $N_E/b$ agrees with the low-frequency noise strength obtained in Ref.~\cite{Kobayashi:2026xqp}. Within the Gaussian approximation of Sec.~\ref{subsec:dissipative-eft}, the leading term in the low-frequency expansion describes white noise. Here we consider frequencies satisfying $\beta_H|\omega|=\beta_0|\omega_\lambda|\ll1$, where $\omega_\lambda=b\omega$.

\paragraph{Entropy production and the first law.}

Along the family of Schwarzschild solutions, the first law reads $\dd m=T_H\,\dd\mathcal S_{\mathrm{BH}}$. For time-dependent tides, Eq.~\eqref{eq:schwarzschild-kms-entropy} adds the correction $(\varepsilon-m)/T_H$ to the equilibrium entropy. Differentiating with respect to proper time and using $T_H=(\beta_0 b)^{-1}$, we obtain
\begin{align}
    T_H\frac{\dd\mathcal S_{\mathrm{KMS}}}{\dd\tau}
    =\frac{\dd \varepsilon}{\dd\tau}
    +\frac{\varepsilon-m}{b}\frac{\dd b}{\dd\tau}.
\end{align}
Since both $\varepsilon-m$ and $\dd b/\dd\tau$ start at quadratic order in the tidal amplitude, the second term contributes only at fourth order. Thus, to quadratic order, the first law holds for the internal energy $\varepsilon$ and the worldline entropy $\mathcal S_{\mathrm{KMS}}$.

Using the entropy balance in Eq.~\eqref{eq:worldline-irreversible-power}, we then obtain the tidal heating rate at leading order in frequency,\begin{align}
    \frac{\dd \varepsilon}{\dd\tau}
    =T_H\frac{\dd\mathcal S_{\mathrm{KMS}}}{\dd\tau}
    =\gamma_E(b)(D_\tau\mathrm E_{ij})(D_\tau\mathrm E^{ij})
    +\gamma_B(b)(D_\tau\mathrm B_{ij})(D_\tau\mathrm B^{ij})
    \geq0.
    \label{eq:schwarzschild-entropy-evolution}
\end{align}
The same expression for $\dd\varepsilon/\dd\tau$ follows directly from the energy balance in Eq.~\eqref{eq:sk-comoving-energy-evolution} upon substituting the dissipative quadrupole response at this order.
The EFT fixes the quadratic form of this rate, whose nonnegativity follows from dynamical KMS symmetry and SK positivity. The absorption matching in Eq.~\eqref{eq:schwarzschild-dissipative-matching} determines the two dissipative coefficients and gives
\begin{align}
    \frac{\dd \varepsilon}{\dd\tau}
    =\frac{16}{45}G_N^5m^6\left[
        (D_\tau\mathrm E_{ij})(D_\tau\mathrm E^{ij})
        +(D_\tau\mathrm B_{ij})(D_\tau\mathrm B^{ij})
    \right].
\end{align}
At leading adiabatic order, we evaluate the response coefficients at a fixed background mass over one period. For a periodic tidal response, $\varepsilon-m$ then returns to its initial value after one period. The cycle-averaged heating rate therefore equals the intrinsic mass-growth rate, $\langle\dd \varepsilon/\dd\tau\rangle=\langle\dd m/\dd\tau\rangle$, in agreement with black-hole perturbation theory~\cite{Poisson:2004cw}.

In the geometric description, this mass increase is associated with horizon shear and can occur even in vacuum. Our result gives the contribution of tidal absorption to the mass balance. Other fluxes, such as the outgoing Hawking flux from an evaporating black hole, enter separately.

Under the same local-equilibrium assumption, the worldline entropy balance also applies to other compact objects in this class, with constitutive functions specific to each object. In a nonrotating neutron star, for example, viscosity damps tidally driven fluid motion, and the resulting heating rate provides a matching condition for the leading dissipative tidal coefficient~\cite{Savic:2026cgy}.

\section{Conclusions and outlook}
\label{sec:conclusion}

In this paper, we have developed a Schwinger–Keldysh worldline EFT for compact objects with dynamical macroscopic state variables. In our minimal realization, restricting worldline reparameterizations to rigid translations of an internal clock makes the induced einbein $b=\dd \tau/\dd\lambda$ a physical state variable. The intrinsic mass, tidal response coefficients, and noise strengths can all depend on $b$. The longitudinal component of the worldline equation, redundant in the conventional theory, now governs the evolution of $b$.

In local thermal equilibrium, this equation takes the form of an entropy balance. In the conservative limit, the entropy is proportional to the conserved Noether charge for rigid translations of the internal clock. Our Noether-like construction based on dynamical KMS symmetry extends this identification to dissipative systems and yields a first-derivative correction to the equilibrium entropy. Furthermore, the fluctuation–dissipation relation ties the entropy production rate to the noise covariance matrix. SK positivity, a consequence of microscopic unitarity, then ensures that this rate is nonnegative along solutions of the deterministic equations of motion.

It is worth emphasizing  that a change in the intrinsic mass $m$ need not signal dissipation. For temperature-independent static tidal couplings, reversible tidal work can change the internal energy $\varepsilon$ while leaving $m$ unchanged. When the couplings depend on temperature, the tides also contribute to the entropy, allowing the temperature and hence $m$ to vary even at fixed entropy.

For a four-dimensional Schwarzschild black hole, both reversible effects are absent at this order because the static Love numbers vanish. By matching to black hole thermodynamics and low-frequency gravitational-wave absorption, we recovered the leading cycle-averaged rate of tidal mass growth from the worldline entropy balance. Under the assumption of local thermal equilibrium at the Hawking temperature, the dissipative coefficients that govern tidal heating also determine the strength of quadrupole fluctuations.

\paragraph{Outlook.}

Our analysis of gravitational tides has focused on the linear quadrupolar response of spinless, isotropic objects with a single macroscopic state variable. As illustrated in Sec.~\ref{subsec:thermodynamic-interpretation}, however, the evolution of $b$ itself provides a source of nonlinear tidal response. For an object initially in equilibrium, the tidally induced change in $b$ starts at second order in the tidal amplitude. The dependence of the linear response coefficients on $b$ can thus generate a cubic contribution to the quadrupole moments. In the presence of dissipation, tidal heating can further introduce a dependence on the history of the applied tidal fields. It would be interesting to investigate whether this history dependence can help disentangle the effects of temperature changes from the nonlinear response present even at fixed temperature.

At fixed $b$, nonlinear tidal response is encoded in higher powers of the tidal fields in the worldline action. Such effects have been studied for black holes~\cite{DeLuca:2023mio,Riva:2023rcm,Iteanu:2024dvx,Combaluzier-Szteinsznaider:2024sgb,Kehagias:2024rtz,Gounis:2024hcm} and neutron stars~\cite{Pani:2025qxs}. Including spatial derivatives of the tidal fields would also extend our analysis to higher multipoles~\cite{Bini:2012gu,Hui:2020xxx,Kalin:2020lmz,Bern:2020uwk,Poisson:2020vap,Poisson:2021yau}, while additional time derivatives would capture higher-order corrections in frequency. Matching higher-order tidal couplings in the SK action would allow us to determine nonlinear corrections to tidal absorption and the accompanying fluctuations.

Another natural direction is to extend our framework to spinning compact objects. Building on the SK description of tidal heating in Ref.~\cite{Goldberger:2020fot}, one could study the coupled evolution of the mass and angular momentum together with the associated fluctuations. In particular, superradiance provides a nontrivial test of the worldline entropy balance, since a Kerr black hole can lose mass while its entropy increases~\cite{Goldberger:2020fot,Bardeen:1973gs,Poisson:2004cw}. It would be interesting to understand how this behavior emerges from dynamical KMS symmetry and microscopic unitarity.

Finally, one could extend the analysis of Sec.~\ref{sec:schwarzschild-example} to evaporating black holes by including the outgoing Hawking flux in the worldline energy balance. This would allow us to study how the tidal response and quadrupole fluctuations evolve as the black hole loses mass. An intriguing application would be to primordial black holes, potentially connecting the quantum physics of black holes with astrophysics and cosmology.

More generally, our symmetry-based approach provides a systematic way to incorporate additional macroscopic state variables, as illustrated by the chemical potential of a charged object in App.~\ref{app:worldlineU1}. We hope that this unified description of an object's motion and the evolution of its internal state will shed light on the principles governing macroscopic dynamics and find applications to phenomena across a wide range of scales in nature.

\acknowledgments
M.I.  was supported by JST BOOST, Grant Number JPMJBS2418.
K.Y. was supported by JST SPRING, Grant Number JPMJSP2108 and by a research encouragement grant from the Iwanami Fujukai.
T.N. was supported by JSPS KAKENHI Grant No. JP26K07101 and by the JGC-S Scholarship Foundation.
This work was supported in part by a grant of access to OpenAI models through the ChatGPT for Academic Researchers program.

\appendix
\section{Worldline EFT with a local \texorpdfstring{$U(1)$}{U(1)} charge}
\label{app:worldlineU1}

In this appendix, we extend our worldline EFT to a charged compact object in Einstein--Maxwell theory. For simplicity, we omit worldline couplings to the gravitational tidal tensors. In Sec.~\ref{app:U(1)}, we incorporate the electromagnetic monopole coupling into the conservative worldline action of Sec.~\ref{sec:worldline-symmetry} and derive the first law for the charged object. In Sec.~\ref{subsec:skU1}, we use the SK formalism to describe the dissipative response and fluctuations of the electric and magnetic dipole moments.

\subsection{Conservative worldline EFT with a local \texorpdfstring{$U(1)$}{U(1)} charge}\label{app:U(1)}
\label{subsec:conservativeU1}

The bulk dynamics are governed by the Einstein–Maxwell action,
\begin{align}
    S_{\rm EM}=\int \dd^4x \sqrt{-g} \left[\frac{M_{\rm Pl}^2}{2}R-\frac{1}{4}F_{\mu\nu}F^{\mu\nu}\right], \quad F_{\mu\nu}\equiv \partial_\mu A_\nu-\partial_\nu A_\mu.
\end{align}

\paragraph{Worldline action and gauge symmetry.}

To construct the worldline action, we first introduce the component of the gauge field along the four-velocity,
\begin{align}
\mu(\lambda) \equiv u^\nu(\lambda) A_\nu(X(\lambda)) .
\end{align}
Under a $U(1)$ gauge transformation,
\begin{align}
A_\nu(x) \to A_\nu(x) + \partial_\nu \alpha(x) ,
\end{align}
this worldline scalar transforms as
\begin{align}
\mu(\lambda) \to \mu(\lambda)
+ \frac{1}{b(\lambda)} \frac{\dd}{\dd\lambda} \alpha(X(\lambda)) .
\end{align}
In Sec.~\ref{subsec:reparam-to-translation}, restricting worldline reparameterizations to rigid
translations allowed us to use the induced einbein $b$ as a
macroscopic state variable.
To treat $\mu$ as an additional state variable, we similarly
retain only those $U(1)$ gauge transformations whose parameter
is constant along the worldline,
\begin{align}
\frac{\dd}{\dd\lambda} \alpha(X(\lambda)) = 0 ,
\end{align}
so that $\mu$ is invariant.\footnote{
Full $U(1)$ gauge invariance can be made manifest by replacing $\mu$ with $\mu + b^{-1}\varphi'$, where the worldline St\"uckelberg phase $\varphi$ transforms as $\varphi \to \varphi - \alpha(X)$. The gauge choice $\varphi'=0$ then leaves precisely the gauge transformations specified above.}
At this stage, we allow the gauge field to enter the worldline action only through $\mu$. Working at zeroth order in the worldline derivative expansion, we then write the conservative
worldline action as
\begin{align}
    S_{\mathrm{g}\text{-}\mathrm{wl}}
    =-\int \dd\lambda\,b\,\Omega(b,\mu),
    \label{eq:grand-action}
\end{align}
where $\Omega(b,\mu)$ is a real function of $b$ and $\mu$. For thermal states, $\mu$ and $\Omega$ can be identified with the chemical potential and the grand potential, respectively, as we show below.

\paragraph{Charge conservation.}

We now show that the Maxwell equation enforces charge conservation even with the restriction on $U(1)$ gauge transformations imposed above. Varying the worldline action with respect to $A_\nu$ at fixed worldline and metric, we obtain the $U(1)$ current
\begin{align}
J_q^\nu(x)
\equiv \frac{1}{\sqrt{-g}}
\frac{\delta S_{\rm g\text{-}wl}}{\delta A_\nu(x)}
= \int \dd\lambda\, q(b,\mu) X'^\nu
\frac{\delta^{(4)}(x-X(\lambda))}{\sqrt{-g}} ,
\end{align}
where we identify the charge carried by the object as
\begin{align}
q(b,\mu) \equiv
-\left(\frac{\partial\Omega}{\partial\mu}\right)_b .
\label{q_def}
\end{align}
With the compact object as the only charged source, the Maxwell equation reads
\begin{align}
\label{Maxwell}
\nabla_\rho F^{\rho\nu} = -J_q^\nu ,
\end{align}
which implies that the current is conserved on shell. Using the explicit form of the current and integrating by parts in $\lambda$, we obtain, up to endpoint contributions,
\begin{align}
0 = \nabla_\nu J_q^\nu(x)
= \int \dd\lambda\, \frac{\dd q}{\dd\lambda}
\frac{\delta^{(4)}(x-X(\lambda))}{\sqrt{-g}} .
\end{align}
It follows that the charge is constant along the worldline,
\begin{align}
\label{eq:wl-charge-conservation}
\frac{\dd q}{\dd\lambda} = 0 .
\end{align}

\paragraph{Rigid translations and thermodynamics.}

In addition to the electric charge $q$, the worldline theory admits a conserved Noether charge associated with rigid translations of $\lambda$. To evaluate this charge, we first compute the canonical momentum conjugate to $X^\nu$. For $L_{\lambda,{\rm g}} \equiv -b\Omega(b,\mu)$, we find
\begin{align}
p_\nu \equiv \frac{\partial L_{\lambda,{\rm g}}}{\partial X'^\nu}
&= (\Omega + b\Omega_{,b} - \mu\Omega_{,\mu})u_\nu
- \Omega_{,\mu} A_\nu \notag \\
&= \varepsilon u_\nu + q A_\nu ,
\end{align}
where we have used Eq.~\eqref{q_def}. From the kinetic momentum $p_\nu - qA_\nu$, we read off the comoving energy
\begin{align}
\varepsilon(b,\mu)
\equiv -u^\nu(p_\nu - qA_\nu)
= \Omega + b\Omega_{,b} - \mu\Omega_{,\mu} .
\label{comoving-energy_A}
\end{align}
The Noether charge for rigid worldline translations defined in Eq.~\eqref{eq:rigid-translation-charge} then takes the form
\begin{align}
Q_{\rm g}
\equiv L_{\lambda,{\rm g}} - p_\nu X'^\nu
= b(\varepsilon - \mu q - \Omega)
= b^2\Omega_{,b} .
\end{align}

Following Sec.~\ref{subsec:thermodynamic-interpretation}, we identify the entropy of a thermal state as
\begin{align}
\label{eq:em-monopole-entropy}
S_{\rm g} \equiv \beta_0 Q_{\rm g}
= \beta_0 b^2\Omega_{,b}
= -\left(\frac{\partial\Omega}{\partial T}\right)_\mu ,
\end{align}
where $T = (\beta_0 b)^{-1}$ is the local temperature. Together with $q = -(\partial\Omega/\partial\mu)_T$ from Eq.~\eqref{q_def}, this gives
\begin{align}
\label{dOmega}
\dd\Omega = -S_{\rm g}\,\dd T - q\,\dd\mu ,
\end{align}
which identifies $\Omega$ as the grand potential and $\mu$ as the chemical potential conjugate to $q$. Using $b\Omega_{,b} = TS_{\rm g}$, we can now rewrite Eq.~\eqref{comoving-energy_A} as
\begin{align}
\label{epsilon-Omega}
\varepsilon = \Omega + TS_{\rm g} + \mu q .
\end{align}
Taking the differential between neighboring thermodynamic states and using Eq.~\eqref{dOmega}, we obtain the first law,
\begin{align}
\label{eq:em-monopole-first-law}
\dd\varepsilon = T\,\dd S_{\rm g} + \mu\,\dd q .
\end{align}

\paragraph{Relation to minimal coupling.}

Finally, let us see how the familiar minimal coupling to the gauge field emerges from Eq.~\eqref{eq:grand-action}. Assuming that Eq.~\eqref{q_def} can be solved locally for $\mu$ at fixed $b$, we introduce the Helmholtz free energy by a Legendre transform with respect to $\mu$,
\begin{align}
f(b,q) \equiv \Omega(b,\mu) + \mu q ,
\qquad \mu = \mu(b,q) .
\end{align}
Using Eqs.~\eqref{dOmega} and~\eqref{epsilon-Omega}, we obtain
\begin{align}
\dd f = -S_{\rm g}\,\dd T + \mu\,\dd q ,
\qquad
\varepsilon = f + TS_{\rm g}
= f + b\left(\frac{\partial f}{\partial b}\right)_q .
\end{align}
At fixed $q$, the latter relation takes the same form as
Eq.~\eqref{eq:dynamical-mass} for a neutral object.

Treating $q(\lambda)$ as an independent worldline variable,
we can equivalently write the conservative worldline action as
\begin{align}
\widetilde{S}_{\rm g\text{-}wl}
= -\int \dd\lambda\, b f(b,q)
+ \int \dd\lambda\, q X'^\nu A_\nu(X) .
\end{align}
Indeed, varying $q$ gives
$(\partial f/\partial q)_b = u^\nu A_\nu(X)$,
and eliminating $q$ using this equation reproduces Eq.~\eqref{eq:grand-action}.
Since $q$ is conserved on shell, the second term reduces to
the familiar minimal coupling $q\int A_\nu\,\dd X^\nu$.

\subsection{Schwinger--Keldysh worldline EFT with a local \texorpdfstring{$U(1)$}{U(1)} charge}
\label{subsec:skU1}

In Sec.~\ref{app:U(1)}, we retained only the electromagnetic monopole coupling. Following Sec.~\ref{sec:SKEFT}, we now construct the SK worldline action for the linear response and Gaussian fluctuations of the electric and magnetic dipole moments. For thermal states, we then impose dynamical KMS symmetry as in Sec.~\ref{sec:dynamicalKMS} and derive the entropy production rate due to the dissipative dipole response.

\subsubsection{Charged worldline action and dipole response}

\paragraph{Covariant building blocks.}

In addition to the symmetries of Sec.~\ref{subsec:local-frame-in-SK}, we impose the restricted $U(1)$ gauge symmetry of Sec.~\ref{app:U(1)} independently on the two SK branches. Explicitly, on each branch $s=1,2$, we require invariance under
\begin{align}
A_{s\mu}(x) \to A_{s\mu}(x) + \partial_\mu \alpha_s(x) ,
\qquad
\frac{\dd}{\dd\lambda} \alpha_s(X_s(\lambda)) = 0 .
\end{align}
The chemical potential $\mu_s \equiv u_s^\mu A_{s\mu}(X_s)$ is therefore invariant under these transformations. To describe the dipole response, we also introduce the electric and magnetic fields in the local rest frame of the object,
\begin{align}
\mathrm E_{si} \equiv e_{si}^\mu u_s^\nu F_{s\mu\nu}(X_s) ,
\qquad
\mathrm B_{si} \equiv e_{si}^\mu u_s^\nu
(\star F_s)_{\mu\nu}(X_s) ,
\end{align}
where $F_{s\mu\nu} \equiv \partial_\mu A_{s\nu}- \partial_\nu A_{s\mu}$ and $\star$ denotes the Hodge dual with respect to the metric $g_{s\mu\nu}$.

Using the common spatial frame of Sec.~\ref{subsec:local-frame-in-SK}, we define the averages and differences by
\begin{align}
\mu(\lambda) &\equiv \frac{\mu_1(\lambda)+\mu_2(\lambda)}{2} ,
& \mu_a(\lambda) &\equiv \mu_1(\lambda)-\mu_2(\lambda) , \\
\mathrm E_i(\lambda) &\equiv
\frac{\mathrm E_{1i}(\lambda)+\mathrm E_{2i}(\lambda)}{2} ,
& \mathrm E_{a,i}(\lambda) &\equiv
\mathrm E_{1i}(\lambda)-\mathrm E_{2i}(\lambda) , \\
\mathrm B_i(\lambda) &\equiv
\frac{\mathrm B_{1i}(\lambda)+\mathrm B_{2i}(\lambda)}{2} ,
& \mathrm B_{a,i}(\lambda) &\equiv
\mathrm B_{1i}(\lambda)-\mathrm B_{2i} (\lambda).
\end{align}
All these quantities are invariant under the doubled spacetime diffeomorphisms and the restricted $U(1)$ gauge transformations on each branch. Under the residual local $SO(3)$ rotations, $\mu$ and $\mu_a$ are scalars, while the electric and magnetic fields transform as vectors. Together with the einbein variables $b$ and $b_a$ defined in Eq.~\eqref{eq:sk-einbein-ra}, these quantities and their covariant worldline derivatives provide the building blocks for the SK worldline
action.

\paragraph{Power counting.}
We follow the power counting of Sec.~\ref{subsec:dissipative-eft}, retaining terms through quadratic order in the difference fields and through quadratic order in the electromagnetic field strength $F_{s\mu\nu}$. We allow arbitrary dependence on $b$ and $\mu$ and count $b_s$, $\mu_s$, $\mathrm E_{si}$, and $\mathrm B_{si}$ as zeroth order in the worldline derivative expansion.
For simplicity, we restrict dissipation and noise to the electric and magnetic dipole channels. Specifically, we retain only non-derivative terms in the coefficients of $b_a$ and $\mu_a$ and omit terms proportional to $b'$ or $\mu'$ in the dipole response. At quadratic order in the difference fields, we retain only the non-derivative noise terms in the two dipole channels. We also omit operators that depend explicitly on the four-acceleration, as discussed in App.~\ref{app:acceleration}.

\paragraph{Dipole response and fluctuations.}

With these assumptions, the parity-even SK worldline action for a spinless, isotropic object takes the form
\begin{align}
S_{\rm SK,g\text{-}wl}
&= \int \dd\lambda\, \Big[
-C_b b_a + bq\mu_a
- b\left(d_E^i \mathrm E_{a,i}
+ d_B^i \mathrm B_{a,i}\right)
\Big] \notag \\
&\quad + \frac{i}{2} \int \dd\lambda\, \Big[
N_E^{\rm em} \mathrm E_{a,i}\mathrm E_a^i
+ N_B^{\rm em} \mathrm B_{a,i}\mathrm B_a^i
\Big] .
\label{SKEFT-U(1)}
\end{align}
At the order of interest, $C_b$ and the electric charge $q$ are linear combinations of $1$, $\mathrm E_i\mathrm E^i$, and $\mathrm B_i\mathrm B^i$, with real coefficients depending only on $b$ and $\mu$.

To relate $C_b$ to the comoving energy, we first compute the projection of the canonical momentum $p_\nu$ along the four-velocity. Since $X_s^{\prime\nu}=b_s u_s^\nu$, varying $b_a$ at fixed $b$ and $u_s^\nu$ changes only the magnitudes of the worldline tangents on the two branches. In particular, at fixed positions and background fields, $\mu_a$, $\mathrm E_{a,i}$, and $\mathrm B_{a,i}$ remain unchanged. Using the definition of the canonical momentum in Eq.~\eqref{eq:sk-worldline-momentum-definition} and the action~\eqref{SKEFT-U(1)}, we thus obtain
\begin{align}
u^\nu p_\nu
&= \left.
u^\nu \frac{\partial L_{\rm SK,g\text{-}wl}}
{\partial X_a^{\prime\nu}}
\right|_{\Phi_a=0}
= \left.
\frac{\partial L_{\rm SK,g\text{-}wl}}{\partial b_a}
\right|_{\Phi_a=0}
= -C_b .
\end{align}
Following Eq.~\eqref{comoving-energy_A}, we then identify the comoving energy as
\begin{align}
\varepsilon \equiv -u^\nu(p_\nu-qA_\nu)
= C_b + \mu q .
\label{epsilon-Cb}
\end{align}

Through first order in worldline derivatives, the electric and magnetic dipole moments take the form
\begin{align}
d_E^i
&= -c_E^{\rm em}\mathrm E^i
+ \frac{\gamma_E^{\rm em}}{b} D_\lambda \mathrm E^i ,
\qquad
d_B^i
= -c_B^{\rm em}\mathrm B^i
+ \frac{\gamma_B^{\rm em}}{b} D_\lambda \mathrm B^i .
\label{d_E^i}
\end{align}
Here $c_{E,B}^{\rm em}$ and $\gamma_{E,B}^{\rm em}$ characterize the static and dissipative dipole responses, respectively, while $N_{E,B}^{\rm em}$ characterize the corresponding noise strengths. All six coefficients depend only on $b$ and $\mu$. At this stage, the static dipole response coefficients are independent of the electromagnetic corrections to $C_b$ and $q$. As we show next, dynamical KMS symmetry relates them through a single grand potential.

\subsubsection{Dynamical KMS symmetry and entropy production}

\paragraph{Dynamical KMS symmetry and thermodynamic identities.}

As in Sec.~\ref{subsec:dynamicalKMS}, we assume that the internal degrees of freedom admit a local thermal description and impose dynamical KMS symmetry. The einbein variables $b$ and $b_a$ transform as in Eq.~\eqref{eq:kms-trsf}. Since the chemical potential and the electric field are even under time reversal, while the magnetic field is odd, the classical dynamical KMS transformation gives
\begin{align}
\widetilde{\mu}(\lambda) &= \mu(-\lambda) ,
& \widetilde{\mu}_a(\lambda)
&= \mu_a(-\lambda) + i\beta_0 \mu'(-\lambda) ,
\notag \\
\widetilde{\mathrm E}_i(\lambda) &= \mathrm E_i(-\lambda) ,
& \widetilde{\mathrm E}_{a,i}(\lambda)
&= \mathrm E_{a,i}(-\lambda)
+ i\beta_0 (D_\lambda \mathrm E_i)(-\lambda) ,
\notag \\
\widetilde{\mathrm B}_i(\lambda) &= -\mathrm B_i(-\lambda) ,
& \widetilde{\mathrm B}_{a,i}(\lambda)
&= -\mathrm B_{a,i}(-\lambda)
- i\beta_0 (D_\lambda \mathrm B_i)(-\lambda) .
\end{align}

We first evaluate the KMS variation of the worldline Lagrangian at vanishing difference fields. At first order in worldline derivatives, only the non-derivative terms linear in the difference fields contribute. Denoting their sum by $L_{\rm cons}^{\rm g}$ as in Eq.~\eqref{eq:sk-worldline-lagrangian-components}, we obtain from Eqs.~\eqref{SKEFT-U(1)} and~\eqref{d_E^i}
\begin{align}
\label{eq:em-kms-variation}
\delta_{\rm KMS} L_{\rm cons}^{\rm g}
= -i\beta_0 \left[
C_b b' - bq\mu'
- bc_E^{\rm em} \mathrm E^i D_\lambda \mathrm E_i
- bc_B^{\rm em} \mathrm B^i D_\lambda \mathrm B_i
\right] .
\end{align}
Dynamical KMS invariance requires this expression to be a total derivative off shell. As in the derivation of Eq.~\eqref{eq:sk-worldline-integrability}, there must therefore exist a local function $\Omega_{\rm g\text{-}wl}$ satisfying
\begin{align}
\label{eq:em-integrability}
\dd(b\Omega_{\rm g\text{-}wl})
= C_b\,\dd b - bq\,\dd\mu
- \frac{bc_E^{\rm em}}{2}\,\dd(\mathrm E_i\mathrm E^i)
- \frac{bc_B^{\rm em}}{2}\,\dd(\mathrm B_i\mathrm B^i) .
\end{align}

Integrating the electromagnetic contributions at fixed $b$ and $\mu$, we obtain the worldline grand potential
\begin{align}
\Omega_{\rm g\text{-}wl}(b,\mu,\mathrm E,\mathrm B)
= \Omega(b,\mu)
- \frac{1}{2}c_E^{\rm em}(b,\mu)\,\mathrm E_i\mathrm E^i
- \frac{1}{2}c_B^{\rm em}(b,\mu)\,\mathrm B_i\mathrm B^i ,
\end{align}
where we have matched its value at vanishing field strength to $\Omega(b,\mu)$ in Eq.~\eqref{eq:grand-action}. The coefficients of $\dd b$ and $\dd\mu$ then determine $C_b$ and $q$, respectively. Together with Eq.~\eqref{epsilon-Cb}, this gives
\begin{align}
C_b &= \left(
\frac{\partial(b\Omega_{\rm g\text{-}wl})}{\partial b}
\right)_{\mu,\mathrm E,\mathrm B} ,
\qquad
q = -\left(
\frac{\partial\Omega_{\rm g\text{-}wl}}{\partial\mu}
\right)_{b,\mathrm E,\mathrm B} ,
\notag \\
\varepsilon &= C_b + \mu q
= \Omega_{\rm g\text{-}wl}
+ b\left(
\frac{\partial\Omega_{\rm g\text{-}wl}}{\partial b}
\right)_{\mu,\mathrm E,\mathrm B}
+ \mu q .
\label{eq:em-state-relations}
\end{align}
The last relation generalizes Eq.~\eqref{comoving-energy_A} to include the static dipole interactions. Thus, dynamical KMS symmetry fixes the electromagnetic corrections to both the comoving energy and the electric charge in terms of the static dipole response coefficients.

\paragraph{Fluctuation--dissipation relations.}

We next consider the KMS variation of the dissipative and noise terms in Eq.~\eqref{SKEFT-U(1)}. As in the derivation of Eq.~\eqref{eq:worldline-local-fdt}, dynamical KMS invariance requires the coefficients of $\mathrm E_{a,i} D_\lambda \mathrm E^i$ and $\mathrm B_{a,i} D_\lambda \mathrm B^i$ in this variation to vanish separately. We thus obtain the local fluctuation--dissipation relations for the electric and magnetic dipole moments,
\begin{align}
\label{eq:em-dipole-fdt}
N_E^{\rm em} = \frac{2\gamma_E^{\rm em}}{\beta_0} ,
\qquad
N_B^{\rm em} = \frac{2\gamma_B^{\rm em}}{\beta_0} .
\end{align}
Furthermore, the SK positivity condition in Eq.~\eqref{eq:sk-positivity} requires $N_E^{\rm em}, N_B^{\rm em} \geq 0$ and hence $\gamma_E^{\rm em}, \gamma_B^{\rm em} \geq 0$.

\paragraph{Worldline entropy and entropy production.}

The fluctuation--dissipation relations in Eq.~\eqref{eq:em-dipole-fdt} ensure that the KMS variations of the dissipative and noise terms cancel.
It then follows from Eqs.~\eqref{eq:em-kms-variation} and~\eqref{eq:em-integrability} that the KMS variation of the worldline Lagrangian is a total derivative with boundary term $K_{\rm KMS}=-i\beta_0 b\Omega_{\rm g\text{-}wl}$.
Following Sec.~\ref{subsec:entropy-production}, we also consider the ordinary first variation under the thermal shift $\delta X_a^\nu=i\beta_0 X^{\prime\nu}$, holding the average fields and the metric and gauge-field differences fixed.
At vanishing difference fields, the resulting boundary term is
$K_{\rm var}=i\beta_0 p_\nu X^{\prime\nu}=-i\beta_0 b C_b$.
Using Eq.~\eqref{eq:em-state-relations}, we thus obtain
the worldline entropy
\begin{align}
S_{\rm g}
&\equiv i(K_{\rm var}-K_{\rm KMS})
= \beta_0 b\left(\varepsilon-\mu q-\Omega_{\rm g\text{-}wl}\right)
\notag \\
&= \beta_0 b^2
\left(\frac{\partial\Omega_{\rm g\text{-}wl}}{\partial b}
\right)_{\mu,\mathrm E,\mathrm B}
= -\left(\frac{\partial\Omega_{\rm g\text{-}wl}}{\partial T}
\right)_{\mu,\mathrm E,\mathrm B} .
\label{eq:em-worldline-entropy}
\end{align}
The first-derivative correction to the entropy in
Eq.~\eqref{eq:kms-worldline-entropy} is absent here because we have
retained only non-derivative terms in $C_b$.
Taking the differential of the comoving energy in
Eq.~\eqref{eq:em-state-relations} and using
Eq.~\eqref{eq:em-integrability}, we obtain the first law,
\begin{align}
\dd\varepsilon
= T\,\dd S_{\rm g}+\mu\,\dd q
- c_E^{\rm em}\mathrm E^i\,\dd\mathrm E_i
- c_B^{\rm em}\mathrm B^i\,\dd\mathrm B_i .
\label{eq:em-first-law}
\end{align}
At vanishing field strength, the entropy and the first law reduce to
Eqs.~\eqref{eq:em-monopole-entropy} and~\eqref{eq:em-monopole-first-law},
respectively.

The dipole contribution to the electromagnetic current is the divergence
of an antisymmetric polarization tensor and is therefore identically
conserved. The Maxwell equation thus continues to imply $q'=0$,
as in Eq.~\eqref{eq:wl-charge-conservation}.
Projecting the deterministic worldline equation derived from
Eq.~\eqref{SKEFT-U(1)} along $u^\nu$ and using $q'=0$,
we obtain the energy balance
\begin{align}
\varepsilon'
= C_b'+q\mu'
= d_E^i D_\lambda\mathrm E_i + d_B^i D_\lambda\mathrm B_i .
\label{eq:em-energy-balance}
\end{align}
Substituting the dipole moments in Eq.~\eqref{d_E^i} into this balance
and comparing with the first law in Eq.~\eqref{eq:em-first-law},
we see that the static dipole contributions cancel.
Using $\dd\tau=b\,\dd\lambda$, we thus obtain the heating rate
in the rest frame of the object,
\begin{align}
T\frac{\dd S_{\rm g}}{\dd\tau}
= \gamma_E^{\rm em}(D_\tau\mathrm E_i)(D_\tau\mathrm E^i)
+ \gamma_B^{\rm em}(D_\tau\mathrm B_i)(D_\tau\mathrm B^i)
\geq 0 .
\label{eq:em-heating-rate}
\end{align}
The delayed response of the electric and magnetic dipole moments
thus converts electromagnetic work into heat, in direct analogy with
the quadrupole contributions in Eq.~\eqref{eq:worldline-irreversible-power}.

Finally, conservation of the total charge $q$ is compatible with
a redistribution of charge within the object.
In the present worldline EFT, the effects of internal charge diffusion
can be encoded in the dipole response coefficients, while the spatial
distributions of charge and current remain unresolved.
Charge exchange with the surroundings could be incorporated by coupling
the worldline to additional charged degrees of freedom, such as particles
that the object can emit or absorb.

\section{Expansion of the tidal components}
\label{app:relative-rotation}
In this appendix, we expand $\mathrm E_{a,ij}$ and
$\mathrm B_{a,ij}$ defined in Eqs.~\eqref{eq:sk-electric-ra}
and~\eqref{eq:sk-magnetic-ra} to first order in $X_a^\mu$.
We also justify neglecting the relative rotation of the two
spatial frames in Sec.~\ref{subsec:DEoM} and derive the
thermal shifts induced by the transformation of $X_a^\mu$
in Eq.~\eqref{eq:kms-retained-field-transformation}.
Throughout this appendix, we set $g_{a\mu\nu}=0$.

\subsection{Expansion in the difference fields}
\label{app:tidal-expansion}
As seen from Eqs.~\eqref{eq:Esij} and~\eqref{eq:Bsij},
the tidal components on each branch depend on the
four-velocity, the spatial frame, and the Weyl tensor
evaluated at $X_s(\lambda)$.
To compare these quantities at equal $\lambda$,
we parallel transport them to the common point
$X(\lambda)$ on the average worldline.
We denote this parallel transport along the unique local
geodesic of the average metric $g_{\mu\nu}$ by $P_s$.
For a vector $V_s^\mu$ at $X_s(\lambda)$, we have,
to first order in the difference fields,
\begin{align}
    (P_sV_s)^\mu
    =V_s^\mu
    \pm\frac{1}{2}\Gamma^\mu_{\rho\sigma}[g](X)
    X_a^\rho V_s^\sigma+O(a^2),
    \label{eq:wl-parallel-propagator}
\end{align}
where the upper and lower signs correspond to
$s=1$ and $s=2$, respectively.

\paragraph{Four-velocity.}
We first consider the four-velocities $u_s^\mu=X_s^{\prime\mu}/b_s$ entering the tidal components.
Along the average worldline, we define the four-velocity with respect to the average metric $g_{\mu\nu}$ by
\begin{align}
    u^\mu\equiv
    \frac{X^{\prime\mu}}
    {\sqrt{-g_{\rho\sigma}X^{\prime\rho}X^{\prime\sigma}}}.
\end{align}
Since the terms linear in the difference fields cancel in the average under the interchange of the two branches, we have
\begin{align}
    u^\mu
    =\frac{(P_1u_1)^\mu+(P_2u_2)^\mu}{2}
    +O(a^2).
    \label{eq:frame-averages}
\end{align}
We define the difference between the two four-velocities by
\begin{align}
    u_a^\mu\equiv (P_1u_1)^\mu-(P_2u_2)^\mu.
    \label{eq:frame-differences}
\end{align}

To express $u_a^\mu$ in terms of $X_a^\mu$, we apply Eq.~\eqref{eq:wl-parallel-propagator} to the worldline tangents $X_s^{\prime\mu}=b_su_s^\mu$.
Taking the difference between the two branches, we obtain
\begin{align}
    D_\lambda X_a^\mu
    &=(P_1X_1')^\mu-(P_2X_2')^\mu+O(a^3)
    \nonumber\\
    &=b_1(P_1u_1)^\mu-b_2(P_2u_2)^\mu+O(a^3)
    \nonumber\\
    &=bu_a^\mu+b_au^\mu+O(a^3).
    \label{eq:tangent-difference}
\end{align}
Here we have used Eqs.~\eqref{eq:frame-averages} and~\eqref{eq:frame-differences} in the last line.
As in Sec.~\ref{subsec:DEoM}, the even powers of the difference fields cancel under the interchange of the two branches.
Substituting the expression for $b_a$ from Eq.~\eqref{eq:sk-einbein-covariant-difference} into Eq.~\eqref{eq:tangent-difference}, we obtain
\begin{align}
    u_a^\mu=\frac{1}{b}\Delta_\nu{}^\mu D_\lambda X_a^\nu+O(a^3),
    \label{eq:Delta-u}
\end{align}
where $\Delta_\nu{}^\mu=\delta_\nu{}^\mu+u_\nu u^\mu$.

\paragraph{Spatial frame and tidal components.}
Along the average worldline, we introduce an orthonormal spatial frame $e_i^\mu$ in the local rest space of $u^\mu$,
\begin{align}
    g_{\mu\nu}u^\mu e_i^\nu=0,
    \qquad
    g_{\mu\nu}e_i^\mu e_j^\nu=\delta_{ij}.
    \label{eq:orthonormality-condition}
\end{align}
These orthonormality conditions leave the orientation of the spatial frame undetermined. We choose the spatial-frame connection along the average worldline to be the same as $\omega_{ij}$ introduced in Eq.~\eqref{eq:sk-branch-frame-connection}.
We fix the initial orientation so that $e_i^\mu$ coincides with the common spatial frame of the two branches when the difference fields vanish.

As for the four-velocities, we parallel transport $e_{1i}^\mu$ and $e_{2i}^\mu$ to $X(\lambda)$.
Since their average is even under the interchange of the two branches, we have
\begin{align}
    e_i^\mu=\frac{(P_1e_{1i})^\mu+(P_2e_{2i})^\mu}{2}+O(a^2).
    \label{eq:spatial-frame-average}
\end{align}
We define the difference between the two spatial frames by
\begin{align}
    e_{a,i}^\mu\equiv (P_1e_{1i})^\mu-(P_2e_{2i})^\mu.
    \label{eq:spatial-frame-difference}
\end{align}
Taking the difference of the orthonormality conditions on the two branches, we find, to first order in the difference fields,
\begin{align}
    u_\mu e_{a,i}^\mu=-e_{i\mu}u_a^\mu,
    \qquad
    e_{i\mu}e_{a,j}^\mu+e_{j\mu}e_{a,i}^\mu=0.
    \label{eq:b-orthonormality-difference}
\end{align}
The first relation fixes the component of $e_{a,i}^\mu$ parallel to $u^\mu$, while the second implies that its spatial components are antisymmetric in $i$ and $j$.
We can therefore write
\begin{align}
    e_{a,i}^\mu
    &=(e_{i\nu}u_a^\nu)u^\mu+\theta_{ij}e_j^\mu+O(a^3)
    \nonumber\\
    &=\frac{1}{b}(e_{i\nu}D_\lambda X_a^\nu)u^\mu
    +\theta_{ij}e_j^\mu+O(a^3),
    \label{eq:Delta-e}
\end{align}
where the antisymmetric tensor
\begin{align}
    \theta_{ij}\equiv\frac12\left(
    e_{j\mu}e_{a,i}^\mu-e_{i\mu}e_{a,j}^\mu
    \right)
    \label{eq:relative-rotation}
\end{align}
describes an infinitesimal relative rotation of the two spatial frames.
The orthonormality conditions alone do not fix this rotation.
The component of $e_{a,i}^\mu$ parallel to $u^\mu$ does not contribute to the tidal differences at this order, since the Weyl tensor and its dual are antisymmetric in each index pair.

We now return to the expansion of the electric tidal difference $\mathrm E_{a,ij}$ defined in Eq.~\eqref{eq:sk-electric-ra}.
In addition to $u_a^\mu$ and $e_{a,i}^\mu$, we need the difference between the values of the Weyl tensor on the two branches.
After parallel transport to $X(\lambda)$, expanding to first order in $X_a^\mu$ gives
\begin{align}
    (P_1C_1)_{\rho\alpha\sigma\beta}
    -(P_2C_2)_{\rho\alpha\sigma\beta}
    =X_a^\mu\nabla_\mu C_{\rho\alpha\sigma\beta}+O(a^3),
    \label{eq:difference-C}
\end{align}
where $C_{\rho\alpha\sigma\beta}$ denotes the Weyl tensor of the average metric evaluated at $X(\lambda)$.
Combining this result with Eqs.~\eqref{eq:Delta-u} and~\eqref{eq:Delta-e}, we obtain
\begin{align}
    \mathrm E_{a,ij}(\lambda)
    &=\mathrm E_{1ij}(\lambda)-\mathrm E_{2ij}(\lambda)
    \nonumber\\
    &=e_i^\rho e_j^\sigma u^\alpha u^\beta
    X_a^\mu\nabla_\mu C_{\rho\alpha\sigma\beta}
    +\frac{2}{b}e_{(i}^\rho e_{j)}^\sigma
    \Delta_\mu{}^\alpha D_\lambda X_a^\mu
    u^\beta C_{\rho\alpha\sigma\beta}
    \nonumber\\
    &\quad+\theta_{ik}\mathrm E_{kj}
    +\theta_{jk}\mathrm E_{ik}+O(a^3).
    \label{eq:sk-electric-covariant-difference}
\end{align}
The magnetic counterpart follows by replacing $C$ with its dual ${}^\star C$ and $\mathrm E$ with $\mathrm B$.

\subsection{Relative rotation of the spatial frames}
\label{app:frame-rotation-order}

We now determine whether the relative rotation $\theta_{ij}$ in Eq.~\eqref{eq:sk-electric-covariant-difference} contributes to the worldline equation of motion through quadratic order in the tidal fields.
Substituting this expansion and its magnetic counterpart into the worldline SK action~\eqref{eq:sk-worldline-effective-action}, we find the terms proportional to $\theta_{ij}$,
\begin{align}
    S_{\rm SK,wl}\supset-2\int\dd\tau\,\theta_{ik}
    \left(\mathcal{Q}_E^{ij}\mathrm E_{kj}
    +\mathcal{Q}_B^{ij}\mathrm B_{kj}\right).
    \label{eq:relative-rotation-action}
\end{align}
Since the induced quadrupole moments are linear in the tidal fields,
the coefficient of $\theta_{ik}$ in Eq.~\eqref{eq:relative-rotation-action} is already quadratic in the tidal fields.
It therefore suffices to determine whether $\theta_{ij}$ has a nonvanishing contribution at zeroth order in the tidal fields.

\paragraph{Evolution of the relative rotation.}
We first derive an equation for $\theta_{ij}$ along an arbitrary average worldline.
We use the remaining common $SO(3)$ rotation to set $\omega_{ij}=0$.
In this frame, $D_\lambda\theta_{ij}=\theta_{ij}'$.

To first order in the difference fields, $e_{i\mu}e_{a,j}^\mu$ is antisymmetric in $i$ and $j$ by Eq.~\eqref{eq:b-orthonormality-difference}.
Equation~\eqref{eq:relative-rotation} therefore gives $\theta_{ij}=-e_{i\mu}e_{a,j}^\mu$.
Differentiating with respect to $\lambda$, we obtain
\begin{align}
    \theta_{ij}'
    =-e_{a,j\mu}D_\lambda e_i^\mu
     -e_{i\mu}D_\lambda e_{a,j}^\mu.
    \label{eq:theta-derivative-product}
\end{align}

To evaluate the first term in Eq.~\eqref{eq:theta-derivative-product}, we note that $e_{j\mu}D_\lambda e_i^\mu=0$ by the definition of the spatial-frame connection.
Thus, $D_\lambda e_i^\mu$ is proportional to $u^\mu$, with the coefficient determined by differentiating the orthogonality condition $u_\mu e_i^\mu=0$ as
\begin{align}
    D_\lambda e_i^\mu
    =(e_{i\nu}D_\lambda u^\nu)u^\mu.
    \label{eq:frame-fw-transport}
\end{align}
Using the first relation in Eq.~\eqref{eq:b-orthonormality-difference}, we obtain
\begin{align}
    -e_{a,j\mu}D_\lambda e_i^\mu
    =(e_{j\mu}u_a^\mu)(e_{i\nu}D_\lambda u^\nu).
    \label{eq:theta-first-term}
\end{align}

To evaluate the second term in Eq.~\eqref{eq:theta-derivative-product}, we use the condition $\omega_{1,ij}=\omega_{2,ij}$ imposed in Sec.~\ref{subsubsec:implementation}.
Expanding the difference between the two spatial-frame connections in Eq.~\eqref{eq:sk-branch-frame-connection} to first order in the difference fields, we obtain
\begin{align}
    0&=\omega_{1,ij}-\omega_{2,ij}
    \nonumber\\
    &=e_{a,i\mu}D_\lambda e_j^\mu
    +e_{i\mu}(D_\lambda e_j)_a^\mu
    +O(a^3).
    \label{eq:frame-connection-difference}
\end{align}
To obtain $(D_\lambda e_j)_a^\mu$, we first take the covariant derivative of each spatial frame along its respective worldline and then parallel transport the resulting vectors to $X(\lambda)$ before taking their difference.
Adding and subtracting $e_{i\mu}(D_\lambda e_j)_a^\mu$ in Eq.~\eqref{eq:theta-derivative-product} and using Eqs.~\eqref{eq:theta-first-term} and~\eqref{eq:frame-connection-difference}, we obtain
\begin{align}
    \theta_{ij}'={}
    2e^\mu_{[i}e^\nu_{j]}
    (D_\lambda u_\mu)u_{a\nu}+e_{i\mu}\left[
        (D_\lambda e_j)_a^\mu
        -D_\lambda e_{a,j}^\mu
    \right].
    \label{eq:omega-expanded}
\end{align}
As discussed after Eq.~\eqref{eq:sk-magnetic-ra}, $D_\lambda$ commutes with taking the difference of the tidal components.
The spatial frames $e_{si}^\mu$ also carry a spacetime index, so we must account for parallel transport between the two worldlines.
To evaluate the term in square brackets in
Eq.~\eqref{eq:omega-expanded}, we introduce an auxiliary parameter $t$ and interpolate between the two worldlines as
\begin{align}
    \mathcal X^\mu(\lambda,t)
    \equiv X^\mu(\lambda)+tX_a^\mu(\lambda),
\end{align}
so that $t=0$ corresponds to the average worldline and
$t=\pm1/2$ to the two branches.
To first order in the difference fields, the differences can be expressed as covariant derivatives with respect
to $t$,\footnote{
Let $P(t)$ denote parallel transport from $\mathcal X(\lambda,t)$ to $X(\lambda)$, so that $P(\pm1/2)=P_{1,2}$ in the notation of App.~\ref{app:tidal-expansion}.
We interpolate the spatial frames such that
\[
    P(t)e_j(\lambda,t)
    =e_j(\lambda)+t e_{a,j}(\lambda)+O(a^2).
\]
Differentiating this relation with respect to $t$ at $t=0$ gives $D_t e_j^\mu=e_{a,j}^\mu$ to first order in the difference fields.
The same argument applies to $D_\lambda e_j^\mu$.
}
\begin{align}
    e_{a,j}^\mu
    =\left.D_t e_j^\mu\right|_{t=0},\qquad
    (D_\lambda e_j)_a^\mu
    =\left.D_tD_\lambda e_j^\mu\right|_{t=0}.
\end{align}
Using $\partial_t\mathcal X^\mu=X_a^\mu$, the commutator of covariant derivatives then gives
\begin{align}
    (D_\lambda e_j)_a^\mu-D_\lambda e_{a,j}^\mu
    &=\left.[D_t,D_\lambda]e_j^\mu\right|_{t=0}
    +O(a^3)
    \nonumber\\
    &=R^\mu{}_{\nu\rho\sigma}
    e_j^\nu X_a^\rho X^{\prime\sigma}+O(a^3),
    \label{eq:frame-derivative-difference}
\end{align}
where $R^\mu{}_{\nu\rho\sigma}$ is the Riemann tensor of the average metric $g_{\mu\nu}$.
Substituting Eq.~\eqref{eq:frame-derivative-difference} into Eq.~\eqref{eq:omega-expanded}, we obtain
\begin{align}
    \theta_{ij}'
    &=R_{\mu\nu\rho\sigma}
    e_i^\mu e_j^\nu X_a^\rho X^{\prime\sigma}
    +2e^\mu_{[i}e^\nu_{j]}
    (D_\lambda u_\mu)u_{a\nu}.
    \label{eq:theta-evolution}
\end{align}
This shows that both spacetime curvature and the acceleration of the average worldline can induce a relative rotation of the two spatial frames even when $\omega_{1,ij}=\omega_{2,ij}=0$.

\paragraph{Power counting.}
We can now determine the order of $\theta_{ij}$ in the tidal fields.
To this end, we expand
\begin{align}
    \theta_{ij}
    =\theta_{ij}^{(0)}+\theta_{ij}^{(1)}+\cdots,
\end{align}
where the superscript $(n)$ denotes the order in the tidal fields.

Let us evaluate Eq.~\eqref{eq:theta-evolution} at zeroth order.
In the external vacuum region, the Riemann tensor coincides with the Weyl tensor and is therefore first order in the tidal fields.
The first term on the right-hand side thus vanishes at zeroth order.
The second term also vanishes by the leading-order geodesic equation for the average worldline, $D_\lambda u^\mu=0$.
Thus, for arbitrary $X_a^\mu$, we obtain
\begin{align}
    \frac{\dd\theta_{ij}^{(0)}}{\dd\lambda}=0.
    \label{eq:relative-rotation-rate}
\end{align}

For initially aligned spatial frames, $\theta_{ij}^{(0)}$ therefore vanishes along the entire worldline.
Thus, $\theta_{ij}$ is at least first order in the tidal fields.
Since its coefficient in Eq.~\eqref{eq:relative-rotation-action}
is already quadratic, the relative rotation contributes to the perturbative worldline equation of motion only at cubic and higher orders in the tidal fields.

\subsection{Variations along the average worldline}
\label{app:variations-along-worldline}

We now derive the thermal shifts of $b_a$, $\mathrm E_{a,ij}$, and $\mathrm B_{a,ij}$ in Eq.~\eqref{eq:kms-trsf} from that of $X_a^\mu$ in Eq.~\eqref{eq:kms-retained-field-transformation}.
The power counting argument in App.~\ref{app:frame-rotation-order} relied on the leading-order equation of motion for the average worldline.
Since dynamical KMS symmetry is imposed off shell, we must determine the variation of the relative rotation without using this equation.

The thermal shift is tangent to the average worldline, so we consider variations of the form
\begin{align}
    \delta X_a^\mu=\alpha(\lambda)X^{\prime\mu},
    \label{eq:sk-longitudinal-displacement}
\end{align}
where $\alpha(\lambda)$ is an arbitrary function, with $\alpha=i\beta_0$ corresponding to the thermal shift. As in Sec.~\ref{subsec:DEoM}, we hold the average fields fixed and evaluate the variations at vanishing difference fields. Using $X^{\prime\mu}=bu^\mu$, we find
\begin{align}
    D_\lambda\delta X_a^\mu
    =(\alpha b)'u^\mu+\alpha b\,D_\lambda u^\mu.
\end{align}
Projecting $D_\lambda\delta X_a^\mu$ parallel and orthogonal to
$u^\mu$ and using Eqs.~\eqref{eq:sk-einbein-covariant-difference}
and~\eqref{eq:Delta-u}, respectively, we obtain
\begin{align}
    \delta b_a
    &=-u_\mu D_\lambda\delta X_a^\mu
    =(\alpha b)',
    \label{eq:sk-longitudinal-einbein-variation}\\
    \delta u_a^\mu
    &=\frac{1}{b}\Delta_\nu{}^\mu D_\lambda\delta X_a^\nu
    =\alpha D_\lambda u^\mu.
    \label{eq:sk-longitudinal-velocity-variation}
\end{align}

The first relation in Eq.~\eqref{eq:b-orthonormality-difference}
fixes the component of $\delta e_{a,i}^\mu$ along $u^\mu$
in terms of $\delta u_a^\mu$.
Varying Eq.~\eqref{eq:Delta-e} at fixed average fields, we obtain
\begin{align}
    \delta e_{a,i}^\mu
    &=(e_{i\nu}\delta u_a^\nu)u^\mu
    +\delta\theta_{ij}e_j^\mu
    \nonumber\\
    &=\alpha D_\lambda e_i^\mu
    +\delta\theta_{ij}e_j^\mu,
\end{align}
where we have used Eqs.~\eqref{eq:sk-longitudinal-velocity-variation}
and~\eqref{eq:frame-fw-transport} in the second line.

It remains to determine the variation $\delta\theta_{ij}$ of the relative rotation. Varying Eq.~\eqref{eq:theta-evolution} at fixed average fields
and using Eq.~\eqref{eq:sk-longitudinal-velocity-variation}, we obtain
\begin{align}
    (\delta\theta_{ij})'
    &=R_{\mu\nu\rho\sigma}
    e_i^\mu e_j^\nu\delta X_a^\rho X^{\prime\sigma}
    +2e^\mu_{[i}e^\nu_{j]}
    (D_\lambda u_\mu)\delta u_{a\nu}
    \nonumber\\
    &=0,
\end{align}
where the first term vanishes by the antisymmetry of the Riemann tensor because $\delta X_a^\mu=\alpha X^{\prime\mu}$, while the second vanishes by antisymmetry in $i$ and $j$ because $\delta u_a^\mu=\alpha D_\lambda u^\mu$. With the initial relative orientation held fixed, we therefore have $\delta\theta_{ij}=0$ along the entire worldline, giving
\begin{align}
    \delta e_{a,i}^\mu=\alpha D_\lambda e_i^\mu.
    \label{eq:sk-longitudinal-frame-variation}
\end{align}

Thus, for both the four-velocity and the spatial frame, the variation of the difference field is given by $\alpha$ times the covariant derivative of the corresponding average field along the worldline. The same holds for the Weyl tensor by Eq.~\eqref{eq:difference-C}. Applying the product rule to the definitions of the tidal components, we finally obtain
\begin{align}
    \delta\mathrm E_{a,ij}
    =\alpha D_\lambda\mathrm E_{ij},
    \qquad
    \delta\mathrm B_{a,ij}
    =\alpha D_\lambda\mathrm B_{ij}.
    \label{eq:sk-longitudinal-variation}
\end{align}
Setting $\alpha=i\beta_0$ reproduces the thermal shifts in Eq.~\eqref{eq:kms-trsf} without using the worldline equation of motion.

\section{Acceleration-dependent operators}
\label{app:acceleration}

In Sec.~\ref{subsec:dissipative-eft}, we omitted operators that depend explicitly on the four-acceleration. We now show that, for the neutral compact object considered there, dynamical KMS symmetry rules out all such operators at the order of interest. We then discuss the additional coupling allowed for the charged object of App.~\ref{app:worldlineU1}.

\paragraph{Allowed operators.}
The spatial components of the four-acceleration provide an additional first-order building block. In the common spatial frame of Sec.~\ref{subsubsec:implementation}, we define
\begin{align}
\mathcal A_{si} \equiv 
 e_{si\mu}b_s^{-1}D_\lambda u_s^\mu ,
\qquad
\mathcal A_i \equiv \frac{\mathcal A_{1i}+\mathcal A_{2i}}{2} ,
\qquad
\mathcal A_{a,i} \equiv \mathcal A_{1i}-\mathcal A_{2i} ,
\label{eq:acc-projection}
\end{align}
where $D_\lambda$ acts on $u_s^\mu$ with the Christoffel symbols $\Gamma^\mu_{\nu\rho}[g_s]$ of $g_s$.

The power counting of Sec.~\ref{subsec:dissipative-eft} allows one factor of the acceleration in terms linear in the difference fields and none in the noise terms. To form a parity-even scalar, we must contract the acceleration $\mathcal A_{si}$ with a polar vector. Through quadratic order in the tidal tensors, the only such vector up to normalization is
\begin{align}
V_i(\mathrm E,\mathrm B)\equiv\epsilon_{ijk}\mathrm E^{j\ell}\mathrm B^k{}_\ell 
\qquad
{\rm with}
\qquad
\epsilon_{123}=1 .
\label{eq:acc-vector}
\end{align}
We thus obtain four additional terms in
the SK worldline Lagrangian,
\begin{align}
\Delta L
&= \alpha_1 \mathcal A_a^i V_i(\mathrm E,\mathrm B)
 + \alpha_2 b_a \mathcal A^i V_i(\mathrm E,\mathrm B)
 + \alpha_3 \mathcal A^i V_i(\mathrm E_a,\mathrm B)
 + \alpha_4 \mathcal A^i V_i(\mathrm E,\mathrm B_a),
\label{eq:acc-operators}
\end{align}
where the four coefficients $\alpha_n$ are real functions of $b$.\footnote{
Since the leading-order equations of motion imply $\mathcal A_{si}=0$ on each branch, these operators could be eliminated at this order by field redefinitions. Such redefinitions may, however, change the form of the dynamical KMS transformations. To preserve the simple transformation laws~\eqref{eq:kms-retained-field-transformation} and \eqref{eq:kms-trsf}, we keep the original worldline variables. For the same reason, we retain the terms proportional to $b'$ in Sec.~\ref{subsec:dissipative-eft}.
}

\paragraph{Dynamical KMS symmetry.}

Since the four-acceleration $\mathcal A_{si}$ is even under time reversal, the classical dynamical KMS transformation of Sec.~\ref{subsec:dynamicalKMS} gives
\begin{align}
\widetilde{\mathcal A}_i(\lambda)
&= \mathcal A_i(-\lambda) ,
\qquad
\widetilde{\mathcal A}_{a,i}(\lambda)
= \mathcal A_{a,i}(-\lambda)
+ i\beta_0 (D_\lambda\mathcal A_i)(-\lambda) .
\label{eq:acc-kms}
\end{align}
Each term in Eq.~\eqref{eq:acc-operators} is odd under time reversal because it contains one magnetic tidal tensor.
The thermal shifts in $\Delta L$ generate terms with two derivatives and no difference fields. Using Eqs.~\eqref{eq:kms-trsf}, \eqref{eq:kms-electric-variation}, and~\eqref{eq:acc-kms}, we thus obtain the part of the KMS variation linear in both derivatives and difference fields,
\begin{align}
\left.\delta_{\rm KMS}(L_{\rm SK,wl}+\Delta L)\right|_{O(a\partial)}=
\boldsymbol a^\top (2\boldsymbol{\Gamma}-\beta_0\mathbf N)
  D_\lambda\boldsymbol r - 2\Delta L .
\label{eq:acc-kms-variation}
\end{align}
As in Sec.~\ref{subsec:dynamicalKMS}, dynamical KMS invariance requires the coefficient of each independent difference field in Eq.~\eqref{eq:acc-kms-variation} to vanish off shell. Since we can vary the acceleration independently of the tidal tensors and their covariant worldline derivatives by varying the metric and its spacetime derivatives, we obtain
\begin{align}
\alpha_1=\alpha_2=\alpha_3=\alpha_4=0 .
\label{eq:acc-zero}
\end{align}

\paragraph{Remark on electromagnetic couplings.}

Let us now see how the above argument extends to the charged object of App.~\ref{app:worldlineU1}. Here we apply the power counting of Sec.~\ref{subsec:dissipative-eft}, allowing the acceleration to appear also in the coefficients of $b_a$ and $\mu_a$. At quadratic order in the electromagnetic field strength, parity invariance requires each acceleration-dependent operator to contain one electric and one magnetic field. As in the gravitational case, all such operators are odd under time reversal, and no noise term can cancel their KMS variation. Dynamical KMS symmetry therefore requires their coefficients to vanish.

At linear order, however, the electric field $\mathrm E_i$ itself provides a polar vector even under time reversal. There are four possible operators, depending on whether the difference field comes from the acceleration, the electric field, the einbein, or the chemical potential. Requiring the dynamical KMS variation of their sum to be a total derivative fixes their coefficients in terms of a single function $H(b,\mu)$. The resulting combination is precisely the one generated by the conservative interaction
\begin{align}
\Delta S_{\rm cons}^{\rm em}
=\int \dd\lambda\,H(b,\mu)\,\mathcal A^i \mathrm E_i .
\label{eq:acc-em-cons}
\end{align}
The leading-order equation of motion is the Lorentz force law, $\varepsilon \mathcal A_i = q\mathrm E_i$. Thus, to first order in the finite-size couplings, we can absorb this interaction into the electric polarizability $c_E^{\rm em}$ by a perturbative redefinition of the worldline.

\bibliographystyle{JHEP}
\bibliography{ref}

\end{document}